\documentclass[aps,pra,twocolumn,10pt,a4paper,notitlepage,raggedbottom,showpacs,showkeys]{revtex4-1}
\usepackage{graphicx}% Include figure files
\usepackage{dcolumn}% Align table columns on decimal point
\usepackage{bm}% bold math
\usepackage{xcolor}
\usepackage{times}
\usepackage{amssymb}
\usepackage{amsmath}
\usepackage{epsfig}
\usepackage{epstopdf}
\usepackage{dsfont}
\usepackage{subfigure}
\usepackage[colorlinks=true,citecolor=blue, linkcolor=blue,urlcolor=blue]{hyperref}
\usepackage{setspace}
\usepackage{bookmark}
\usepackage{amsthm}
\usepackage{mathtools}
\usepackage{etoolbox}
\usepackage{amsfonts}
\usepackage{needspace}

\theoremstyle{definition}
\newtheorem{theorem}{Theorem}

\newtheorem{conjecture}{Conjecture}
\colorlet{revisionred}{black}
\colorlet{fixedmatchingred}{black}
\newenvironment{fixedmatchingrevision}{\color{fixedmatchingred}}{\par}
\DeclareRobustCommand{\revisedtext}[1]{\textcolor{revisionred}{#1}}
\newenvironment{revision}{\color{revisionred}}{\par}
\forcsvlist{\listadd\revisedbibkeys}{BaiYeWang2009,%
  MintertBuchleitner2007,VerstraeteVerschelde2002,Beigi2021,%
  Fang2026Depolarization,HarremoesTopsoe2001,Harrow2013,%
  Horodecki1996Separability}
\AtBeginEnvironment{thebibliography}{%
  \let\originalbibitem\bibitem
  \renewcommand{\bibitem}[2][]{%
    \ifinlist{#2}{\revisedbibkeys}{\color{revisionred}}{\readingcolor}%
    \originalbibitem[#1]{#2}%
  }%
}
\definecolor{Green3}{rgb}{0.80,0.87,0.76}
\newif\ifdarkmode
\definecolor{darkbg}{HTML}{1E1E1E}
\definecolor{darkfg}{HTML}{D4D4D4}
\newcommand{\readingcolor}{%
  \ifdarkmode\color{darkfg}\else\color{black}\fi
}

\makeatletter
\AtBeginDocument{%
  \ifdarkmode
    \pagecolor{darkbg}%
  \else
    \pagecolor{white}%
  \fi
  \readingcolor
  \global\let\default@color\current@color
}
\pretocmd{\titleblock@produce}{\readingcolor}
  {}{\PackageError{darkmode}{Title patch failed}{}}
\apptocmd{\frontmatter@abstract}{\readingcolor}
  {}{\PackageError{darkmode}{Abstract patch failed}{}}
\makeatother

\AtBeginDocument{\singlespacing\setlength{\emergencystretch}{2em}}
\begin{document}

\title{\texorpdfstring{Cross-System Pairwise Entanglement \textemdash{} Lower Bounds on I-Concurrence\\and Trade-offs with Subsystem Purity}{Cross-System Pairwise Entanglement \textemdash{} Lower Bounds on I-Concurrence and Trade-offs with Subsystem Purity}}

\author{Dong-Dong Dong}
\affiliation{State Key Laboratory of Opto-Electronic Information Acquisition and Protection Technology, School of Materials Science and Engineering, and School of Physics, Anhui University, Hefei
  230601,  People's Republic of China}
\author{Wen-Hao Zhang}
\affiliation{State Key Laboratory of Opto-Electronic Information Acquisition and Protection Technology, School of Materials Science and Engineering, and School of Physics, Anhui University, Hefei
  230601,  People's Republic of China}
\author{Xue-Ke Song}%
%\email{songxk@ahu.edu.cn}
\affiliation{State Key Laboratory of Opto-Electronic Information Acquisition and Protection Technology, School of Materials Science and Engineering, and School of Physics, Anhui University, Hefei
  230601,  People's Republic of China}

\author{Liu Ye}
\affiliation{State Key Laboratory of Opto-Electronic Information Acquisition and Protection Technology, School of Materials Science and Engineering, and School of Physics, Anhui University, Hefei
  230601,  People's Republic of China}
\author{Dong Wang}
\email{dwang@ahu.edu.cn}
\affiliation{State Key Laboratory of Opto-Electronic Information Acquisition and Protection Technology, School of Materials Science and Engineering, and School of Physics, Anhui University, Hefei
  230601,  People's Republic of China}

\date{\today}

\begin{abstract}
\begin{revision}
For arbitrary multiqubit mixed states, we determine the minimum
normalized I-concurrence across a bipartition at each fixed sum
of squared cross-system concurrences. This gives a tight lower
bound on collective entanglement from two-qubit marginals.
Using the average Bell fidelity of matched pairs to bound the
concurrence sum from below gives a sharp I-concurrence lower
bound accessible with three local Pauli settings.
The concurrence-based lower bound implies a
universal linear upper bound on the concurrence sum at fixed
subsystem purity.
We determine the exact fixed-purity boundary for arbitrary
four-qubit states and derive a sharp benchmark for one-sided
unitary orbits of paired-product states. Numerical searches
support extending the four-qubit boundary to the five-qubit
$2|3$ partition. For six qubits, we determine the fixed-purity
optimum within a symmetric paired family, and numerical searches
support the resulting candidate boundary.
\textcolor{fixedmatchingred}{For general bipartitions, we obtain a sharp
fixed-purity upper bound on the sum of squared concurrences over a
prescribed matching covering the smaller subsystem. We conjecture
that this bound also holds for the sum over all cross-system pairs.}
\end{revision}
\end{abstract}
\keywords{pairwise entanglement, subsystem purity, concurrence, multiqubit systems, entanglement monogamy}
\pacs{03.67.Mn, 03.65.Ud, 03.67.-a}

\maketitle
\readingcolor

\section{Introduction}

Quantum entanglement, as one of the most fundamental and striking features of quantum mechanics, represents the non-local correlation that cannot be explained by classical physics. It serves as an essential resource for a wide range of quantum information processing tasks, including quantum cryptography \cite{Ekert1991}, quantum teleportation \cite{Bennett1993}, and superdense coding \cite{Bennett1992}. Consequently, the characterization and quantification of entanglement have attracted considerable attention over the past few decades \cite{PhysRevLett.78.2275, Horodecki2009}. While bipartite entanglement for two-qubit systems is well understood through computable measures such as concurrence \cite{PhysRevLett.78.5022, Wootters1998} and negativity \cite{Vidal2002}, there are generally no analytically computable entanglement measures for high-dimensional bipartite mixed states, and deciding the separability of such mixed states has been proven to be an NP-hard problem \cite{Gurvits2003}. Beyond the bipartite case, the scenario becomes significantly more complex in multipartite systems due to the rich and intricate structures of quantum correlations.

A fundamental property governing the distribution of entanglement in multipartite systems is the monogamy of entanglement, which states that quantum correlation cannot be freely shared among multiple parties. This restricted sharing was first mathematically formalized by Coffman, Kundu, and Wootters (CKW) for three-qubit systems \cite{Coffman2000}. For pure three-qubit states, the residual tangle quantifies genuine tripartite entanglement~\cite{Dong2024_MPC}. This framework was later generalized to $n$-qubit systems by Osborne and Verstraete \cite{Osborne2006}, and has since inspired various extensions, including strong monogamy \cite{Regula2014,ppcz-znyt} and alternative monogamy inequalities using different entanglement measures \cite{PhysRevA.75.062308,PhysRevA.79.012329, PhysRevA.89.034303,PhysRevLett.113.100503}.
Furthermore, significant efforts have also been dedicated to introducing power exponents to restore or tighten monogamy relations \cite{PhysRevA.90.024304,Luo2015Monogamy,Jin2017QIP, Jin2018PRA}.
Beyond qubits, extending monogamy relations to higher-dimensional systems remains a highly active endeavor. Pioneering this direction, Koashi and Winter  established monogamy relations in arbitrary dimensions for one-way distillable entanglement and squashed entanglement \cite{Koashi2004}. Although standard concurrence-based inequalities were later shown to fail in higher dimensions \cite{Ou2007}, alternative mathematical frameworks have been successfully developed. These include characterizing monogamy without inequalities \cite{Gour2018} and proving the monogamy of the entanglement of formation under general concave-function conditions \cite{Guo2019}.

\begin{revision}
Cross-system entanglement sharing has also been studied for specific
classes of states~\cite{Man2010,Liang2020,LiXieZhangFan2024}.
Concurrence monogamy has also been studied for two-qubit
blocks~\cite{BaiYeWang2009}. For two multiqubit
subsystems, we ask how much collective entanglement can be guaranteed
by the ordinary concurrences of the cross-system pairs. We also ask
how much pairwise entanglement can be distributed across the partition
at a given subsystem purity.

We prove a sharp lower bound on the normalized I-concurrence of any
multiqubit mixed state using the sum of squared cross-system
concurrences. Every value of this sum has a state that attains the
bound. The result also provides a universal linear upper bound at
fixed subsystem purity. We then determine the exact boundary for
arbitrary four-qubit states across the $2|2$ partition and derive
a sharp benchmark for one-sided unitary orbits of paired-product
states. We test the extension of the four-qubit boundary to the
five-qubit $2|3$ partition by numerical optimization. For six qubits, we prove
optimality within a symmetric paired family and test its candidate
boundary by numerical optimization
and random-state sampling.
\textcolor{fixedmatchingred}{We then establish the sharp fixed-purity
bound for a prescribed matching covering the smaller subsystem in
general bipartitions and conjecture the same bound for the sum over
all cross-system pairs.}
\end{revision}

\section{\revisedtext{Lower bounds on I-concurrence}}
\label{sec:general-bounds}

To characterize entanglement distribution between
multi-qubit subsystems,
we first review the standard mathematical formulation of bipartite entanglement. Specifically, we employ concurrence as the primary quantifier to characterize the pairwise entanglement distributed between individual qubits across different subsystems.
For a general mixed two-qubit state $\rho_{AB}$, the concurrence $\mathcal{C}_{AB}$ is determined by the eigenvalues of the non-Hermitian matrix $R = \rho_{AB} \tilde{\rho}_{AB}$. The formula is given by \cite{Wootters1998}
\begin{equation}
    \mathcal{C}_{AB} = \max\{0, \lambda_1 - \lambda_2 - \lambda_3 - \lambda_4\},
    \label{Eq.c4}
\end{equation}
where $\lambda_1 \geq \lambda_2 \geq \lambda_3 \geq \lambda_4$ are the square roots of the eigenvalues of $R$. Here, $\tilde{\rho}_{AB}$ denotes the spin-flipped density matrix defined as
\begin{equation}
    \tilde{\rho}_{AB} = (\sigma_y \otimes \sigma_y) \rho_{AB}^* (\sigma_y \otimes \sigma_y),
\end{equation}
where $\rho_{AB}^*$ is the complex conjugate of $\rho_{AB}$, and $\sigma_y$ represents the Pauli-$Y$ matrix.

Using this pairwise quantifier, the traditional monogamy of entanglement for a tripartite system $\rho_{ABC}$ is characterized by the CKW inequality \cite{Coffman2000}, which is expressed as
\begin{equation}
    \mathcal{C}_{A|BC}^2 \geq \mathcal{C}_{AB}^2 + \mathcal{C}_{AC}^2,
    \label{Eq.CKW}
\end{equation}
where $\mathcal{C}_{A|BC}$ denotes the concurrence under the bipartite split $A|BC$.
For an $n$-qubit system $\rho_{A_1 A_2 \dots A_n}$, this relation is extended to the generalized CKW inequality \cite{Osborne2006}:
\begin{equation}
    \mathcal{C}_{A_1|A_2 \dots A_n}^2 \geq \sum_{i=2}^{n} \mathcal{C}_{A_1 A_i}^2.
    \label{Eq.GenCKW}
\end{equation}
These standard formulations bound the distribution of bipartite entanglement by focusing on a single-qubit subsystem.

\begin{revision}
Let $A=\{A_1,\dots,A_m\}$ and $B=\{B_1,\dots,B_{n_B}\}$ with
$1\le m=n_A\le n_B$. Write $\rho_A=\operatorname{Tr}_B\rho_{AB}$
and $\mathcal P_A=\operatorname{Tr}\rho_A^2$. The sum over all
cross-system pairs is
\begin{equation}
  y(\rho_{AB})=\sum_{i=1}^{m}\sum_{j=1}^{n_B}
                    \mathcal C_{A_i B_j}^{\,2},
  \label{eq:cross-concurrence-sum}
\end{equation}
where $\mathcal C_{A_i B_j}=\mathcal C(\rho_{A_i B_j})$.
For a pure state, the normalized I-concurrence
across $A|B$ is~\cite{PhysRevA.64.042315}
\begin{equation}
  \mathcal C_{\mathrm I}^{\mathrm{norm}}(|\psi\rangle)
    =\sqrt{\frac{1-\mathcal P_A}{1-2^{-m}}}.
  \label{eq:normalized-i-concurrence}
\end{equation}
For a mixed state $\rho_{AB}$, it is the infimum of
$\sum_r p_r\mathcal C_{\mathrm I}^{\mathrm{norm}}(|\psi_r\rangle)$
over all pure-state ensembles of $\rho_{AB}$.

\begin{theorem}
  \label{thm:general-i-concurrence}
  For any state $\rho_{AB}$ on this partition,
  \begin{equation}
    \mathcal C_{\mathrm I}^{\mathrm{norm}}(\rho_{AB})\ge\sqrt{y/m}.
    \label{eq:general-mixed-i-concurrence}
  \end{equation}
  For every $y\in[0,m]$, the bound is attained by mixing the all-zero
  state with a product of $m$ cross-system Bell pairs, with any unpaired
  qubits in $|0\rangle$.
\end{theorem}

\begin{proof}
We prove $y\le m(1-\mathcal P_A)/(1-2^{-m})$ for pure states by
induction on $m$, with the multiqubit CKW inequality as the base
case $m=1$~\cite{Osborne2006}. For the induction step, split $A$ into
$k$-qubit $K$ and $(m-k)$-qubit $L$, with $1\le k<m$.
Let $y_K$ and $y_L$ sum the squared pairwise concurrences across
$K|B$ and $L|B$, respectively, so $y=y_K+y_L$.
Measure $L$ in a basis $\{|x\rangle_L\}_{x=1}^{d_L}$ with $d_L=2^{m-k}$.
Outcome $x$ has probability $p_x=\operatorname{Tr}\tau_x$, where
$\tau_x={}_L\langle x|\rho_A|x\rangle_L$. For $p_x>0$, the conditional
state on $K|B$ is pure with marginal $\tau_x/p_x$ on $K$.

Averaging over outcomes preserves each $K$--$B$ pair marginal.
Convexity of concurrence and the Euclidean triangle inequality,
followed by the induction hypothesis and Cauchy--Schwarz, give
\begin{align}
\sqrt{y_K}
&\le\sqrt{\frac{k}{1-2^{-k}}}
     \sum_{x=1}^{d_L}\sqrt{p_x^2-\operatorname{Tr}\tau_x^2},
     \nonumber\\
y_K&\le\frac{kd_L}{1-2^{-k}}
     \sum_{x=1}^{d_L}(p_x^2-\operatorname{Tr}\tau_x^2).
\label{eq:conditional-row-purity}
\end{align}
Terms with $p_x=0$ vanish. For a Haar-random orthonormal basis of $L$,
\begin{equation}
\mathbb E\sum_x (|x\rangle\langle x|)^{\otimes2}
    =\frac{I_{L\otimes L}+\mathsf{Swap}_L}{d_L+1},
\label{eq:haar-basis-moment}
\end{equation}
where $\mathsf{Swap}_L$ exchanges the two copies of $L$~\cite{Harrow2013}.
Let $\mathcal P_K=\operatorname{Tr}\rho_K^2$ and
$\mathcal P_L=\operatorname{Tr}\rho_L^2$ be the marginal purities.
Tracing the moment against $\rho_L^{\otimes2}$ gives
$\mathbb E\sum_x p_x^2=(1+\mathcal P_L)/(d_L+1)$.
Tensoring the moment with the swap on the two copies of $K$ and tracing
against $\rho_A^{\otimes2}$ gives
$\mathbb E\sum_x\operatorname{Tr}\tau_x^2=(\mathcal P_K+\mathcal P_A)/(d_L+1)$.
It follows that
\begin{equation}
\left(1-2^{-k}\right)\left(1+d_L^{-1}\right)\frac{y_K}{k}
+\mathcal P_K-\mathcal P_L\le 1-\mathcal P_A.
\label{eq:subset-linear-purity-bound}
\end{equation}
Adding the inequality with $K$ and $L$ exchanged cancels the purity
difference. Averaging over $k$-qubit subsets $K$ replaces both $y_K/k$
and $y_L/(m-k)$ by $y/m$, whose combined coefficient is $2(1-2^{-m})$.
This completes the induction.

For any pure-state ensemble $\rho_{AB}=\sum_r p_r\rho_r$, with
$\rho_r=|\psi_r\rangle\langle\psi_r|$, convexity and the triangle
inequality give $\sqrt{y(\rho_{AB})}\le\sum_r p_r\sqrt{y(\rho_r)}$.
Apply the pure-state bound $\sqrt{y(\rho_r)}\le
\sqrt m\,\mathcal C_{\mathrm I}^{\mathrm{norm}}(|\psi_r\rangle)$
and take the infimum over ensembles to get
Eq.~\eqref{eq:general-mixed-i-concurrence}.

For sharpness, take $p=\sqrt{y/m}$ and
\begin{equation}
  \rho_p=p|\Phi_m\rangle\langle\Phi_m|
         +(1-p)|0^{m+n_B}\rangle\langle 0^{m+n_B}|,
  \label{eq:bell-mixture-equality}
\end{equation}
where $|\Phi_m\rangle=\bigotimes_{i=1}^{m}|\Phi^+\rangle_{A_iB_i}
\otimes|0\rangle^{\otimes(n_B-m)}$ and
$|\Phi^+\rangle=(|00\rangle+|11\rangle)/\sqrt2$.
The matched marginal
$p|\Phi^+\rangle\langle\Phi^+|+(1-p)|00\rangle\langle00|$
has concurrence $p$, and the unmatched cross-system marginals
are separable, so $y(\rho_p)=mp^2=y$. The two components have
normalized I-concurrences $1$ and $0$, so the ensemble average
$p$ attains the lower bound.
\end{proof}

\begin{samepage}
Equation~(2c) of Bai \textit{et al.}~\cite{BaiYeWang2009} uses the
same sum $y$ across one two-qubit block and the remaining two-qubit
blocks, each with a rank-two marginal. In the $2|2$ case these
rank conditions restrict the state to an effective $2\otimes2$
support. Wootters' equal-concurrence decomposition~\cite{Wootters1998}
then makes the convex roof of squared concurrence equal to the
square of the concurrence convex roof. In our normalization, their
bound for these mixed states is
$[\mathcal C_{\mathrm I}^{\mathrm{norm}}(\rho_{AB})]^2\ge 2y/3$.
Equation~\eqref{eq:general-mixed-i-concurrence} gives a squared lower
bound of $y/2$ for arbitrary $2|n_B$ states and $y/m$ for larger
blocks.
\par
\end{samepage}

Equation~\eqref{eq:general-mixed-i-concurrence} and the purity-difference
bound of Mintert and Buchleitner~\cite{MintertBuchleitner2007} provide
complementary lower bounds on normalized I-concurrence.
Consider a $2|2$ state formed from two independent
pairs, each in $\frac12|\Phi^+\rangle\langle\Phi^+|+\frac18 I_4$.
Both matched concurrences are $1/4$, giving a lower bound of $1/4$ from
Eq.~\eqref{eq:general-mixed-i-concurrence}. The purity-difference
bound gives zero because $\operatorname{Tr}\rho_{AB}^2=(7/16)^2<1/4$
and $\mathcal P_A=\mathcal P_B=1/4$. For a four-qubit GHZ state
across the same $2|2$ partition, $y=0$ and the purity-difference
bound gives $\sqrt{2/3}$.
Whenever $y>0$, some cross-system two-qubit marginal has a negative
partial transpose~\cite{Horodecki1996Separability}. As this partial
transpose is a reduction of $\rho_{AB}^{T_A}$, the latter has a
negative eigenvalue and the partial-transpose and realignment bound
of Chen \textit{et al.}~\cite{PhysRevLett.95.040504} is positive.

With qubit-resolved readout, the two-qubit marginals needed for
Eq.~\eqref{eq:general-mixed-i-concurrence} can be reconstructed from
nine local Pauli settings. Choosing one shared axis for the qubits in
$A$ and one for the qubits in $B$ from $\{X,Y,Z\}$ yields the
corresponding correlator for every cross-system pair in each setting,
along with the single-qubit expectation values.

For a fixed set of $m$ disjoint cross-system pairs, label them
$A_iB_i$ and let $F_i=\langle\Phi^+|\rho_{A_i B_i}|\Phi^+\rangle$.
Writing $\bar F=m^{-1}\sum_i F_i$, we have
\begin{equation}
 \mathcal C_{\mathrm I}^{\mathrm{norm}}(\rho_{AB})
 \ge \sqrt{y/m} \ge (2\bar F-1)_+,
 \label{eq:mean-bell-fidelity}
\end{equation}
where $x_+=\max\{0,x\}$. The first inequality is
Eq.~\eqref{eq:general-mixed-i-concurrence}. The root mean square of
the matched concurrences is bounded above by $\sqrt{y/m}$ and below
by their arithmetic mean. The pairwise bound
$\mathcal C_{A_iB_i}\ge(2F_i-1)_+$~\cite{VerstraeteVerschelde2002}
ensures that this mean is at least $(2\bar F-1)_+$.
Both inequalities are attained simultaneously at every fixed
$\bar F=f\in[0,1]$. For $f\ge1/2$, the mixture in
Eq.~\eqref{eq:bell-mixture-equality} with $p=2f-1$ attains them.
For $f\le1/2$, take independent pairs in the separable mixture of
$|00\rangle$ and $|01\rangle$ with weights $2f$ and $1-2f$.

Each $F_i$ equals $(1+\langle X_iX_i'\rangle-\langle
Y_iY_i'\rangle+\langle Z_iZ_i'\rangle)/4$, where unprimed and primed
Pauli operators act on $A_i$ and $B_i$, respectively. Measuring all qubits along $X$, $Y$, and $Z$ in
three separate settings gives the correlators for all matched pairs.
This fidelity guarantee can also be derived by combining known
entropy bounds for the same Bell overlaps with a fixed-purity entropy
upper bound~\cite{Beigi2021,Fang2026Depolarization,HarremoesTopsoe2001}.
The sum of pairwise entanglement of formation (EOF) over disjoint
cross-system pairs is a lower bound on both the EOF and the entanglement
cost across $A|B$~\cite{Dong2026TwoQubitCost}.
\end{revision}

\Needspace{12\baselineskip}
\begin{samepage}
\section{\revisedtext{Fixed-purity upper bounds}}
\label{sec:fixed-purity-boundaries}

\begin{revision}
The concavity of $\sqrt{1-\operatorname{Tr}\rho_A^2}$ implies that
$\mathcal C_{\mathrm I}^{\mathrm{norm}}(\rho_{AB})$ is at most
$\sqrt{(1-\mathcal P_A)/(1-2^{-m})}$ for any mixed state. Combining this
with Theorem~\ref{thm:general-i-concurrence} yields
\begin{equation}
  y\le\frac{m}{1-2^{-m}}(1-\mathcal P_A).
  \label{eq:general-purity-bound}
\end{equation}
A product of $m$ Bell pairs and a pure $A|B$ product state attain the
endpoints at $\mathcal P_A=2^{-m}$ and $1$, respectively, making
Eq.~\eqref{eq:general-purity-bound} the tightest affine upper bound in
$\mathcal P_A$.
\end{revision}
\end{samepage}

\subsection{Exact four-qubit boundary}
\label{sec:four-qubit-boundary}

\begingroup
\begin{theorem}
\label{thm:four-family-optimum}
Any four-qubit state $\rho_{AB}$ partitioned as $A_1A_2|B_1B_2$
satisfies the sharp bound
\begin{equation}
\begin{aligned}
\sum_{i=1}^{2}\sum_{j=1}^{2}\mathcal C_{A_iB_j}^{2}
&\le \mathcal U(\mathcal P_A)=\frac{2\gamma(2+\gamma)^2}{(2+\gamma^2)^2},\\
\mathcal P_A
&=\frac14+\frac{(1-\gamma)(6-2\gamma-\gamma^2)}{2(2+\gamma^2)^2},
\quad 0\le\gamma\le1.
\end{aligned}
\label{eq:four-exact-boundary}
\end{equation}
As $\gamma$ increases from $0$ to $1$, the purity decreases strictly from
$1$ to $1/4$, so each $\mathcal P_A$ determines a unique $\gamma$.
For $\mathcal P_A<1$, every state attaining
the bound has two disjoint positive cross-system concurrences.
In qubit order $A_1A_2B_1B_2$, one attaining pure state is
\begin{equation}
\begin{aligned}
|\Psi_2(\gamma)\rangle
 &=a_0|0000\rangle
   +a_1\bigl(|0101\rangle+|1010\rangle\bigr)\\
 &\quad{}+a_2|1111\rangle,\\
(a_0,a_1,a_2)&=\kappa(1+\xi,\sqrt{\gamma},1-\xi),\\
\kappa&=\tfrac12\sqrt{(2+\gamma)/(2+\gamma^2)},\\
\xi&=\sqrt{(1-\gamma)(2-\gamma)/(2+\gamma)}.
\end{aligned}
\label{eq:param_state}
\end{equation}
\end{theorem}

\begin{proof}
We first optimize over normalized nonnegative amplitudes
in Eq.~\eqref{eq:param_state}, with $a_0\ge a_2$ and
$w=2(a_0a_2-a_1^2)\ge0$. Define $t=4a_1^2$.
Normalization gives $(a_0+a_2)^2=1+w$ and
$(a_0-a_2)^2=1-w-t$. Thus this family is parameterized by
$0\le w\le1$ and $0\le t\le1-w$.
The two matched concurrences equal $2a_1(a_0+a_2)$ and the other
two vanish. Thus $\mathcal P_A=a_0^4+2a_1^4+a_2^4$ and
\begin{equation}
\begin{aligned}
\mathcal P_A&=1-\frac{w^2}{2}-\frac{2+w}{2}t+\frac{t^2}{4},\\
y&=2t(1+w).
\end{aligned}
\label{eq:four-family-reduction}
\end{equation}
Fix $\mathcal P_A\in(1/4,1)$. Since $\partial \mathcal P_A/\partial t=-(2+w-t)/2<0$,
the purity constraint defines $t=t(w)$ for
$0\le w\le\bar w=\min\{\sqrt{4\mathcal P_A-1},\sqrt{2(1-\mathcal P_A)}\}$.
Implicit differentiation gives $t'=-(2w+t)/(2+w-t)\in[-1,0]$.
Writing $H(w)=t(1-t)-2w(1+w)$, we have
\begin{equation}
\begin{aligned}
\frac{dy}{dw}&=\frac{2H(w)}{2+w-t},\\
H'(w)&=(1-2t)t'-2-4w\le-1-4w<0.
\end{aligned}
\label{eq:four-family-derivative}
\end{equation}
At $w=0$, $t=2(1-\sqrt{\mathcal P_A})$ and $H(0)>0$. At $\bar w>0$, either
$t=0$ or $t=1-\bar w$, and $H(\bar w)<0$.
The maximum therefore occurs at the unique zero of $H$.
At $H=0$, let $\gamma=t/(1+w)$. Then $2w=\gamma(1-t)$ and
\[
t=\frac{\gamma(2+\gamma)}{2+\gamma^2},\qquad w=\frac{\gamma(1-\gamma)}{2+\gamma^2}.
\]
For $0\le \gamma\le1$ these values satisfy $0\le t\le1-w$.
The normalization identities give $\kappa=\tfrac12\sqrt{1+w}$
and $\xi=\sqrt{(1-w-t)/(1+w)}$.
Substituting $t$ and $w$ gives Eqs.~\eqref{eq:four-exact-boundary}
and \eqref{eq:param_state}. The purity takes endpoint values
$\mathcal P_A(0)=1$ and $\mathcal P_A(1)=1/4$. Its derivative satisfies
$2(2+\gamma^2)^3\mathcal P_A'(\gamma)=-16-20\gamma+30\gamma^2-2\gamma^3-\gamma^4<0$ on $[0,1]$,
using $\gamma^2\le \gamma$. Thus each purity corresponds to exactly one $\gamma$.

Appendix~\ref{app:four-global} proves $y\le \mathcal U(\mathcal P_A)$ for every
four-qubit pure state of subsystem purity $\mathcal P_A$. It uses the CKW
inequality for edges sharing a qubit, singular-value compression
and a four-amplitude comparison for two disjoint edges, and a
spin-flip estimate for three or four positive edges. The state
in Eq.~\eqref{eq:param_state} attains $y=\mathcal U(\mathcal P_A)$, establishing
the exact boundary for pure states.

\begin{samepage}
To extend the bound to mixed states, let
$r_A=\|\rho_A-I_A/4\|_F=\sqrt{\mathcal P_A-1/4}$ be the
Hilbert--Schmidt distance from the maximally mixed state and put
$\mathcal F(r_A)=\sqrt{\mathcal U(1/4+r_A^2)}$. Differentiating
Eq.~\eqref{eq:four-exact-boundary} for $0<\gamma<1$ gives
\[
\begin{aligned}
\frac{d\mathcal U}{d\mathcal P_A}&=-\frac{4(\gamma+2)}{4-\gamma},\\
\mathcal F'(r_A)&=-2\sqrt{\frac{(1-\gamma)(6-2\gamma-\gamma^2)}
                                    {\gamma(4-\gamma)^2}}.
\end{aligned}
\]
\par
\end{samepage}
The numerator under the square root decreases with $\gamma$,
and the denominator increases. Since $r_A$ also decreases with
$\gamma$, $\mathcal F'$ is negative and decreases with $r_A$.
Thus $\mathcal F$ is decreasing and concave, including the endpoints
by continuity.

Take any pure-state decomposition
$\rho_{AB}=\sum_k p_k|\psi_k\rangle\langle\psi_k|$, with corresponding
values $y_k$ and $r_{A,k}$. The triangle inequality gives
$r_A\le\sum_k p_k r_{A,k}$. Convexity of the two-qubit
concurrences~\cite{Wootters1998} and the Euclidean triangle
inequality give $\sqrt y\le\sum_k p_k\sqrt{y_k}$. The pure-state
bound and concavity then give
\[
\sqrt y\le\sum_k p_k\mathcal F(r_{A,k})
\le\mathcal F\left(\sum_k p_k r_{A,k}\right)
\le\mathcal F(r_A).
\]
Squaring proves the bound for $\rho_{AB}$. At equality with
$\mathcal P_A<1$, each pure component with nonzero concurrence
sum attains the pure-state bound. Equality in the first norm
estimate requires the pure-component concurrence vectors with
nonzero norm to be proportional and the mixed-state vector to be
their weighted sum. Thus the mixed state also has exactly two
disjoint positive cross-system concurrences.
\end{proof}
\endgroup

For the $2|2$ partition, $\alpha=2$ is the only
positive exponent for which the symmetric paired family attains the global
maximum of $\sum_{i,j}\mathcal C_{A_iB_j}^{\alpha}$ at every subsystem
purity. Within this family, $\mathcal C_{A_1B_1}=\mathcal C_{A_2B_2}$
and $\mathcal C_{A_1B_2}=\mathcal C_{A_2B_1}=0$.
Write $\delta=1-\mathcal P_A$. For $\mathcal P_A\ge1/2$, a single entangled
pair with pure spectators has squared concurrence $2\delta$ on one edge.
At the same purity, a generalized $W$ state with equal amplitudes within each subsystem
has squared concurrence $\delta/2$ on each of four edges.
Since the maximal squared sum in the symmetric family satisfies
$\mathcal U(\mathcal P_A)\sim 2\delta$ as $\mathcal P_A\to1^-$, the
ratios to its maximal power sum $2(\mathcal U/2)^{\alpha/2}$ satisfy
\[
\frac{(2\delta)^{\alpha/2}}{2(\mathcal U/2)^{\alpha/2}}
\ \to\ 2^{\alpha/2-1},\qquad
\frac{4(\delta/2)^{\alpha/2}}{2(\mathcal U/2)^{\alpha/2}}
\ \to\ 2^{1-\alpha/2}
\]
for the single-pair and $W$ states, respectively. The first limit
exceeds $1$ for each fixed $\alpha>2$, and the second for each fixed
$0<\alpha<2$. Thus the corresponding state exceeds the family maximum
at sufficiently high purity.

\subsection{\revisedtext{Paired-product orbit bound}}

\begin{revision}
We next derive a benchmark for the four-qubit boundary and for
larger partitions by restricting the optimization to states obtained
from independent pairs by a unitary on one side of the partition.
\end{revision}

\begingroup
\begin{theorem}
\label{thm:paired-product-orbit}
Let $1\le m=n_A\le n_B$ and consider the paired-product state
\[
\sigma_{AB}=
\left(\bigotimes_{i=1}^{m}\sigma_{A_iB_i}\right)
\otimes\sigma_{B_{\mathrm{rest}}},
\]
where each $\sigma_{A_iB_i}$ is an arbitrary two-qubit state,
and $\sigma_{B_{\mathrm{rest}}}$ is a state on any remaining qubits of $B$.
The last factor is omitted if $n_A=n_B$.
If $\rho_{AB}=V\sigma_{AB}V^\dagger$ with $V=U_A\otimes I_B$
or $V=I_A\otimes U_B$ for subsystem unitaries $U_A$ and $U_B$, then
\begin{equation}
\sum_{i=1}^{m}\sum_{j=1}^{n_B}\mathcal C_{A_iB_j}^{2}
\le \sum_{i=1}^{m}\mathcal C^2(\sigma_{A_iB_i})
\le 2m\bigl(1-\mathcal P_A^{1/m}\bigr).
\label{Eq:MainInequality}
\end{equation}
At every admissible subsystem purity, a product of $m$ identical
pure pairs with $V=I_{AB}$ attains the bound.
\end{theorem}

\begin{proof}
Let $\sigma_{A_i}=\operatorname{Tr}_{B_i}\sigma_{A_iB_i}$ and
$p_i=\operatorname{Tr}\sigma_{A_i}^2$ be its purity.
The input marginal factorizes, and either choice of $V$ preserves
the purity of the $A$ marginal, so
\begin{equation}
\sigma_A=\bigotimes_{i=1}^m\sigma_{A_i},\qquad
\mathcal P_A=\prod_{i=1}^m p_i.
\label{Eq:FactorizedState}
\end{equation}

First take all input factors to be pure, with each pair in
$|\phi_i\rangle_{A_iB_i}$. When $V=U_A\otimes I_B$, apply CKW
to each $B_i$ for $i\le m$. Its one-qubit marginal is unchanged,
so its budget for squared concurrence is
$2(1-\operatorname{Tr}\sigma_{B_i}^2)=\mathcal C^2(|\phi_i\rangle)$.
The remaining qubits of $B$ are uncorrelated with $A$.
For $V=I_A\otimes U_B$, apply the same argument to each $A_i$,
whose marginal is unchanged. Summing the CKW inequalities
in either case gives
\begin{equation}
\sum_{i=1}^{m}\sum_{j=1}^{n_B}\mathcal C_{A_iB_j}^{2}
\le \sum_{i=1}^{m}\mathcal C^2(|\phi_i\rangle).
\label{Eq:SingleQubitCKW}
\end{equation}

For mixed inputs, use Wootters' pure-state decomposition of each
$\sigma_{A_iB_i}$ in which every component has concurrence
$\mathcal C(\sigma_{A_iB_i})$~\cite{Wootters1998}. Take the tensor
product of these decompositions and any pure-state decomposition of
$\sigma_{B_{\mathrm{rest}}}$, and apply $V$ to every pure component.
Convexity of squared concurrence for each reduced two-qubit state
and Eq.~\eqref{Eq:SingleQubitCKW} give the first inequality below.
The pure-state formula for concurrence and concavity of the
single-qubit linear entropy give the second.
\begin{equation}
\sum_{i=1}^{m}\sum_{j=1}^{n_B}\mathcal C_{A_iB_j}^{2}
\le \sum_{i=1}^{m}\mathcal C^2(\sigma_{A_iB_i})
\le 2\sum_{i=1}^{m}(1-p_i).
\label{Eq:SummedCKW_clean}
\end{equation}
Finally, the arithmetic--geometric mean inequality gives
\begin{equation}
\sum_{i=1}^{m}p_i\ge m\left(\prod_{i=1}^{m}p_i\right)^{1/m}
=m\mathcal P_A^{1/m},
\label{Eq:AM-GM}
\end{equation}
which yields Eq.~\eqref{Eq:MainInequality}. Identical pure pairs
with single-qubit purity $\mathcal P_A^{1/m}$ and $V=I_{AB}$ attain it.
\end{proof}
\endgroup

\subsection{\revisedtext{Four- and five-qubit trade-offs}}

\begin{revision}
For every $1/4<\mathcal P_A<1$, the exact boundary lies between the
paired-product benchmark and the universal linear upper bound,
\begin{equation}
  4(1-\sqrt{\mathcal P_A})<\mathcal U(\mathcal P_A)
  <\frac83(1-\mathcal P_A).
  \label{eq:four-boundary-comparison}
\end{equation}
The right inequality follows by substituting the parametrization in
Eq.~\eqref{eq:four-exact-boundary} into Eq.~\eqref{eq:general-purity-bound}.
\end{revision}
The left-hand side is the four-qubit specialization of the paired-product
orbit bound in Theorem~\ref{thm:paired-product-orbit}.
\revisedtext{In the proof of Theorem~\ref{thm:four-family-optimum}, the
state at $w=0$ is a product of two identical pure pairs and attains
this benchmark.}
The positive initial derivative in
Eq.~\eqref{eq:four-family-derivative} shows that increasing $w$
at fixed $\mathcal P_A$ increases $y$ above this value.

\begin{figure}[t]
    \centering
    % \columnwidth �ʺ�˫���Ű棬����ǵ������Ը�Ϊ���ʵĿ����� 0.5\textwidth
    \includegraphics[width=\linewidth]{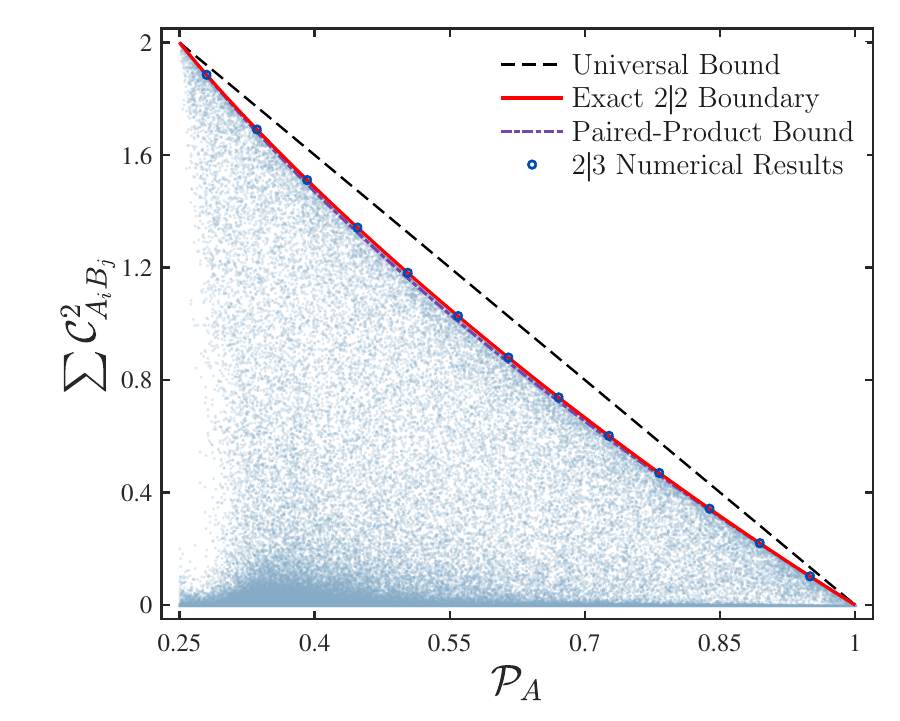}
    \caption{\revisedtext{Sum of squared cross-system concurrences
    versus subsystem purity for the $2|2$ and $2|3$ partitions.
    The black dashed line is the universal upper bound in
    Eq.~\eqref{eq:general-purity-bound}. The solid red curve is the
    exact $2|2$ boundary from Theorem~\ref{thm:four-family-optimum}
    and the candidate boundary for $2|3$. The purple dash-dotted
    curve is the paired-product orbit bound from
    Theorem~\ref{thm:paired-product-orbit} for $m=2$.
    Blue open circles show the best $2|3$ numerical values.
    Light-blue dots represent $10^5$ randomly generated five-qubit
    pure states.}}
    \label{fig:general_bound}
\end{figure}

\revisedtext{For the $2|2$ partition, Fig.~\ref{fig:general_bound}
shows that the exact maximum of $y$ decreases from $2$ to $0$ as
$\mathcal P_A$ increases from $1/4$ to $1$.}
\revisedtext{The gap between the exact boundary and the paired-product
orbit bound peaks at $\Delta y_{\max}\simeq0.0192$ for
$\mathcal P_A\simeq0.513$.}

\begin{revision}
For the $2|3$ partition, the same red curve is attainable by
appending an independent pure qubit $B_3$ to the four-qubit state
in Eq.~\eqref{eq:param_state}, which preserves $\mathcal P_A$ and $y$.
To test this candidate boundary, we maximize $y$ by sequential
quadratic programming over normalized complex five-qubit pure
states at 13 equally spaced purities from $0.28$ to $0.95$. At each
purity we retain the best feasible value from five starts,
using perturbations of the embedded state and states with random
local Schmidt bases. The best five-qubit values in
Fig.~\ref{fig:general_bound} agree with $\mathcal U(\mathcal P_A)$
to within $10^{-7}$, and all sampled values lie at or below the
candidate curve within the same tolerance.
\end{revision}

\Needspace{9\baselineskip}
\section{\revisedtext{Six qubits and larger partitions}}
\label{sec:larger-systems}

\subsection{\revisedtext{Six-qubit systems}}
\label{sec:six-qubit-boundary}

{The exact four-qubit boundary is attained by
a paired state with equal amplitudes at the two Hamming-weight-one
strings. To test whether this structure persists for the six-qubit partition}
$A=\{A_1,A_2,A_3\}$ and $B=\{B_1,B_2,B_3\}$,
we consider the symmetric paired family
\begin{equation}
|\Psi_3\rangle
=
\sum_{k=0}^{3}
a_k
\sum_{|z|=k}
|z\rangle_A |z\rangle_B ,
\label{eq:six-symmetric-family}
\end{equation}
where $z\in\{0,1\}^3$ denotes a three-bit computational-basis string
and $|z|$ is its Hamming weight.
{The complex amplitudes $a_k$ satisfy
$|a_0|^2+3|a_1|^2+3|a_2|^2+|a_3|^2=1$.
The concurrence sum and subsystem purity of this state are
\begin{align}
y&=
12\big|a_0a_1^*+2a_1a_2^*+a_2a_3^*\big|^2,
\label{eq:six_specific_y}
\\
\mathcal{P}_A
&=
|a_0|^4+3|a_1|^4+3|a_2|^4+|a_3|^4.
\end{align}
}
\begin{theorem}
\label{thm:six-family-optimum}
{
Consider the normalized six-qubit pure states in
Eq.~\eqref{eq:six-symmetric-family} with complex amplitudes.
At each fixed purity $\mathcal P_A\in(1/8,1)$, every maximizer of $y$
in this family has the same tuple of moduli
$(|a_0|,|a_1|,|a_2|,|a_3|)$ up to reversal.
The maximizing tuple with nonnegative real amplitudes and $a_0>a_3$
is parameterized by}
\begin{equation}
\begin{aligned}
(a_0,a_1,a_2,a_3)
&=
\frac{1}{\sqrt{2R}}
\Big(
1+\sqrt{s},\,
u+v\sqrt{s},\\
&\qquad
u-v\sqrt{s},\,
1-\sqrt{s}
\Big),\\
R
&=
1+3u^2+s(1+3v^2).
\end{aligned}
\label{eq:six-3branch-param}
\end{equation}
where $0<u<1$, $0<v<u$, and $s\in(0,1)$ is determined by
\begin{equation}
\label{eq:six-s-relation}
s=
\frac{
4u+3vu-3vu^3-9u^2+3u^4+2
}{
9v^3u-9v^2u^2-9vu+3u^2+4u+2
},
\qquad
Q_u(v)=0,
\end{equation}
with
\begin{equation}
\label{eq:six-Qu-def}
\begin{aligned}
Q_u(v)
&=(12u^3-3u)v^4+(-12u^4+9u^2+8u+1)v^3\\
&\quad{}-(9u^3+3u)v^2+(3u^4+8u^3+3u^2-16u-4)v\\
&\quad{}-u^3+4u.
\end{aligned}
\end{equation}
For each $0<u<1$, the quartic condition selects a unique physical
root $0<v<u$, which in turn determines $s\in(0,1)$.
The purity decreases strictly from $1$ to $1/8$ as $u$ increases
from $0$ to $1$, so each interior purity selects a unique $u$.
The endpoint maximum values are $y=3$ at $\mathcal P_A=1/8$
and $y=0$ at $\mathcal P_A=1$.
\end{theorem}
The computer-assisted proof of Theorem~\ref{thm:six-family-optimum},
based on exact polynomial elimination and rational sign tests,
is given in Appendix~\ref{app:sixproof}.

\begin{figure}[t]
    \centering
    \includegraphics[width=\linewidth]{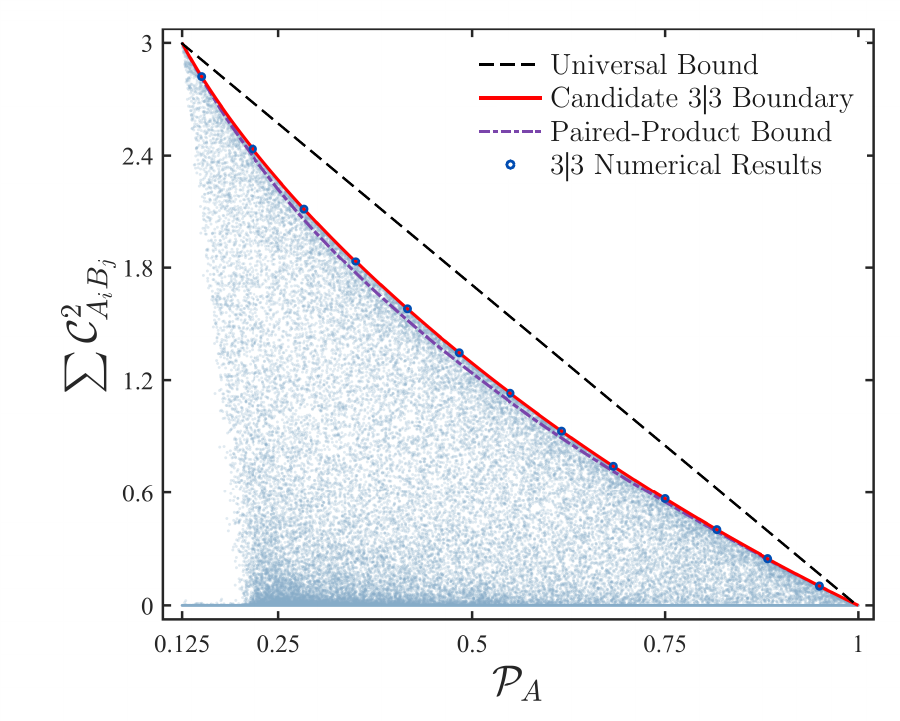}
 \caption{Trade-off relation between the subsystem purity
$\mathcal{P}_{A}$ and the total cross-system pairwise entanglement
$y$ for six-qubit pure states. {
Blue open circles show the best numerical values at the 13 target
purities, and the red solid curve is the candidate boundary
proved optimal within the symmetric paired family in Theorem~\ref{thm:six-family-optimum}.
The purple dash-dotted curve gives the restricted bound
$6(1-\mathcal{P}_A^{1/3})$ from {Theorem~\ref{thm:paired-product-orbit}}.
\revisedtext{The black dashed line is the universal upper bound in
Eq.~\eqref{eq:general-purity-bound}.} Light-blue dots represent $10^5$ randomly generated pure states.
}}
    \label{fig:six_tradeoff}
\end{figure}

{
Figure~\ref{fig:six_tradeoff} compares the candidate boundary with
numerical results and random-state samples. At 13 equally spaced target
purities from $0.15$ to $0.95$, we maximize $y$ by sequential quadratic
programming over the full space of normalized complex six-qubit pure
states. For each target we take the best of three runs initialized with
perturbations of the candidate state and plot the attained purity.
We also sample $10^5$ six-qubit pure states. Neither check finds a
deviation above the candidate boundary exceeding $10^{-7}$. The candidate
decreases monotonically from $3$ to $0$ as $\mathcal P_A$ increases from
$1/8$ to $1$. It lies slightly
above the paired-product orbit bound of
Theorem~\ref{thm:paired-product-orbit} at interior purities and
coincides with it at both endpoints. Global optimality remains
conjectural.
\par}

\begin{fixedmatchingrevision}
\subsection{Sharp bound for a fixed matching}
\label{sec:fixed-matching-bound}

Consider a partition $A|B$ with $2\le m=n_A\le n_B$.
For a fixed matching, label the matched output qubits $B_1,\ldots,B_m$,
and let $B'$ be their register. Define the symmetric paired state
\begin{equation}
\label{Eq:ConjState}
|\Psi_m\rangle_{AB'}=
\sum_{k=0}^{m} a_k\sum_{|z|=k}|z\rangle_A|z\rangle_{B'},
\end{equation}
where $z$ is an $m$-bit string, $|z|$ is its Hamming weight, and
$a_k\ge0$ with $\sum_{k=0}^m\binom{m}{k}a_k^2=1$. The remaining
output qubits may be in any normalized pure state independent of $AB'$.
In this family, the matched concurrences are equal and all other
cross-system concurrences vanish. Thus
\begin{align}
y &=
\label{Eq:ConjUpperBound}
4m\left(\sum_{k=0}^{m-1}\binom{m-1}{k}a_k a_{k+1}\right)^2,\\
\mathcal P_A &=\sum_{k=0}^{m}\binom{m}{k}a_k^4.
\end{align}
Let $\mathcal U_m(\mathcal P_A)$ be the maximum of this expression
for $y$ over the nonnegative normalized amplitudes at the stated purity.

\begin{theorem}
\label{thm:fixed-matching}
At each fixed purity $\mathcal P_A\in[2^{-m},1]$, any state on
$A|B$ satisfies
\begin{equation}
\label{eq:fixed-matching-bound}
\sum_{i=1}^m \mathcal C_{A_i B_i}^2\le\mathcal U_m(\mathcal P_A).
\end{equation}
A state in the family of Eq.~\eqref{Eq:ConjState} attains equality.
\end{theorem}

The proof first uses singular-value compression to reduce the
optimization for a fixed matching to states with equal bit strings
on $A$ and $B'$. A rearrangement on the Boolean cube then shows
that the optimal amplitudes can be chosen to depend only on
Hamming weight. Appendix~\ref{app:fixed-matching} gives the proof.
In particular, the six-qubit curve of Theorem~\ref{thm:six-family-optimum}
gives the exact bound for the sum on three disjoint cross-system pairs.

\end{fixedmatchingrevision}

\subsection{\revisedtext{Conjecture for larger partitions}}
\label{sec:larger-system-conjecture}

\begin{fixedmatchingrevision}
Theorem~\ref{thm:fixed-matching} gives the exact bound for a fixed
matching. We now ask whether the same bound applies when every
cross-system pair is included. Theorem~\ref{thm:four-family-optimum}
establishes the $2|2$ case. The five- and six-qubit numerical
results motivate the extension to larger partitions.

\begin{conjecture}
\label{conj:paired-boundary}
For any partition $A|B$ with $2\le m=n_A\le n_B$ and fixed purity
$\mathcal P_A\in[2^{-m},1]$, the sum $y$ over all cross-system
pairs is maximized over pure states by a state in the family of
Eq.~\eqref{Eq:ConjState}, with any remaining output qubits in an
independent pure state.
\end{conjecture}
\end{fixedmatchingrevision}

\begin{revision}
For the unbalanced $2|n_B$ partitions, adjoining $n_B-2$ independent
pure qubits on side $B$ retains the four-qubit value
$\mathcal U(\mathcal P_A)$. The conjecture predicts that this value is
also the upper boundary in the full $2|n_B$ state space.
\end{revision}

\begin{samepage}
{
If the conjecture holds for pure states, the same paired pure states
maximize $y$ at each fixed subsystem purity over all density operators.
To see this, fix $\rho_{AB}$ and consider the density operators
$\sigma_{AB}$ satisfying
$\operatorname{Tr}[(\rho_A\otimes I_B)\sigma_{AB}]=\mathcal P_A$.
This set contains $\rho_{AB}$. Its extreme points are pure because any
state of rank at least two admits opposite small Hermitian perturbations
on its support that preserve both its trace and the specified expectation
value. By convexity of squared concurrence, some pure state $\sigma_{AB}$
in this set satisfies $y(\sigma_{AB})\ge y(\rho_{AB})$.
Its marginal obeys
$\operatorname{Tr}\sigma_A^2-\mathcal P_A=\|\sigma_A-\rho_A\|_F^2\ge0$.
The paired factor determines both $y$ and
$\mathcal P_A$. Interpolating the probabilities
$q_z=a_{|z|}^2$ toward the uniform distribution lowers the purity
continuously to $2^{-m}$ within this family. Each matched concurrence
is a sum of geometric means of these probabilities and is concave,
so it cannot decrease as the probabilities approach the uniform
distribution, where it equals $1$. The unmatched concurrences vanish,
so $\mathcal U_m$ is nonincreasing in purity. The pure-state conjecture
then gives
\[
y(\rho_{AB})\le y(\sigma_{AB})
\le \mathcal U_m(\operatorname{Tr}\sigma_A^2)
\le \mathcal U_m(\mathcal P_A).
\]
The converse follows by restricting the maximization to pure states.
\par}
\end{samepage}

{For every $m\ge2$ and every interior purity
$2^{-m}<\mathcal P_A<1$, the maximum within this family strictly
exceeds the paired-product bound $2m(1-\mathcal P_A^{1/m})$ of
Theorem~\ref{thm:paired-product-orbit}. The product state attaining that bound has
$a_k=a_0r^k$ with $0<r<1$. At this state the gradients of
normalization and purity are independent, and stationarity of the
adjacent-layer overlap in the expression for $y$ would require
$(m-k)r+k/r=\lambda+\mu r^{2k}$ for all $k$ and constants
$\lambda,\mu$. The second difference at $k=0,1,2$ forces
$\mu=0$, in conflict with the nonzero slope $1/r-r$.
Thus a fixed-purity variation of the layer amplitudes strictly
increases $y$.}

{
For $m>3$, optimizing the paired family becomes more difficult as the
number of amplitudes and the complexity of the stationarity equations
grow. The conjectured boundary depends on only the $m+1$ Hamming-sector
amplitudes in Eq.~\eqref{Eq:ConjState}.
\par}

\section{Conclusion}

\begin{revision}
We determined the exact minimum normalized I-concurrence of a
multiqubit mixed state at a given sum of squared cross-system
concurrences. We derived a tight lower bound from the average Bell
fidelity of matched pairs, accessible with three Pauli settings.
We also obtained a universal linear constraint at fixed subsystem
purity, found the exact boundary for arbitrary four-qubit states, and
derived a sharp benchmark for one-sided unitary orbits of paired-product
states. Numerical optimization supported extending the four-qubit
boundary to the five-qubit
$2|3$ partition. For six qubits, we established the optimum within
a symmetric paired family.
Numerical optimization and random-state sampling supported its
optimality in the full pure-state space.
\textcolor{fixedmatchingred}{For general bipartitions, we proved that
symmetric paired states attain the fixed-purity bound for any
prescribed matching covering the smaller subsystem. The extension to
the sum over all cross-system pairs remains a conjecture with
equivalent pure-state and mixed-state formulations.}
\end{revision}

\begin{acknowledgements}
We set the research objectives and directed the proof strategy.
OpenAI Codex (GPT-6 Astra, GPT-6.2 Astra, GPT-6.1 Sol, and GPT-6.2 Sol)
assisted with parts of the proofs, preparation of verification and
plotting scripts, and manuscript revisions. We reviewed the material
included in the submission and take full responsibility for this work.

This work was supported by the National Science
Foundation of China under (Grants No. 12475009 and
No. 12075001), Anhui Provincial Key Research and
Development Plan (Grant No. 2022b13020004), Anhui
Province Science and Technology Innovation Project
(Grant No. 202423r06050004),  Anhui Provincial
University Scientific Research Major Project (Grant
No. 2024AH040008), and the Anhui Provincial Natural Science Foundation (Grant No. 2508085ZD001).
\end{acknowledgements}

\section*{Conflict of Interest}
The authors declare that they have no conflict of interest.

\bibliography{ref}

\appendix

\begingroup
\section{\texorpdfstring{\revisedtext{Pure-state optimality in Theorem~\ref{thm:four-family-optimum}}}{Pure-state optimality in Theorem 2}}
\label{app:four-global}

Write $\delta=1-\mathcal P_A$. The main proof obtains the boundary
$\mathcal U(\mathcal P_A)$ in Eq.~\eqref{eq:four-exact-boundary} by maximizing
over the family with independent parameters $w$ and $t$.
We first compare
$\mathcal U(\mathcal P_A)$ with states having at most two positive cross-system
concurrences. We then bound states with three or four positive
concurrences strictly below $\mathcal U(\mathcal P_A)$ for $\mathcal P_A<1$.

\subsection{At most two positive cross-system concurrences}

Two positive edges sharing one qubit have squared sum at most
$2\delta$. For example, measure $A_2$ in any orthonormal basis to
obtain a pure-state ensemble on $A_1B_1B_2$. In each outcome, the
CKW inequality~\cite{Coffman2000} bounds the sum for $A_1B_1$ and $A_1B_2$
by twice the linear entropy of $B$. Concurrence squared is convex,
and linear entropy is concave. Averaging gives the bound with the
original marginal $\rho_B$. The same argument covers a single
positive edge.

For two disjoint edges, relabel them as $A_1B_1$ and $A_2B_2$. We use the
variational formula for two-qubit concurrence~\cite[Eq.~(66)]{Eisert2007Witnesses}.
In suitable individual qubit bases an arbitrarily accurate
witness value on a positive edge has the form
$2\operatorname{Re}\rho_{00,11}-r\rho_{01,01}-r^{-1}\rho_{10,10}$,
with $r>0$. The bases on both disjoint edges can be chosen
independently.

To compress one edge, write the coefficient matrix across $A|B$
in $2\times2$ blocks $T_{uv}$, whose row and column indices within
each block are the two bits on that edge. The spectator bits are
$u$ and $v$. Replace every block by its decreasing singular values
on the diagonal. Its Frobenius norm is unchanged. Convexity
applied to the original conditional pure states on the compressed
edge gives an upper bound $2\sum_{uv}|\det T_{uv}|$ on its
concurrence. This value is attained after compression, because
the new marginal is supported on $|00\rangle,|11\rangle$ and its
coherence is nonnegative. On the other edge, the witness
populations are sums of squared block norms and the witness
coherence is a sum of block inner products. The real parts of
these products cannot decrease by the von Neumann trace inequality.
The purity cannot decrease either. In its expansion, each term
$\operatorname{Tr}(T_{uv}T_{u'v}^{\dagger}
T_{u'v'}T_{uv'}^{\dagger})$ has real part at most the product sum
of the decreasing singular values of the four factors. Indeed, if
$R$ is the product of their largest singular values and $D$ is
the modulus of their product determinant, the trace modulus is at
most $s+D/s\le R+D/R$, where $s$ is the largest singular value of
the product. The function $s+D/s$ increases for $s\ge\sqrt D$,
and continuity covers singular factors.

Compressing the two edges in sequence preserves the equal-bit
support already imposed on the first edge and yields
$\sum_{z\in\{0,1\}^2}c_z|z,z\rangle$ with $c_z\ge0$. If its
purity exceeds $\mathcal P_A$, interpolate the probabilities $c_z^2$ toward
$1/4$ until the purity is $\mathcal P_A$. Each matched concurrence is
$2\sum_{z_i=0}\sqrt{c_z^2c_{z\oplus e_i}^2}$, where $e_i$
flips the $i$th bit. Joint concavity of the geometric mean bounds
this concurrence along the interpolation from below by the
chord to its uniform value $1$. Taking the original witness
errors to zero and using compactness yields a paired state of
purity $\mathcal P_A$ that dominates both original concurrences.

Write the four paired amplitudes as $(p_0,p_1,p_2,p_3)$ in
binary order, and set $u=p_0^2+p_3^2$, $v=p_1^2+p_2^2$,
$h_0=2p_0p_3$ and $k_0=2p_1p_2$. Flipping one bit simultaneously
on both sides puts $u\ge v$ without changing the objective. Then
\[
\mathcal P_A=u^2+v^2-(h_0^2+k_0^2)/2,\qquad y=4(uv+h_0k_0).
\]
If $u\ge\sqrt{\mathcal P_A}$, then $h_0^2+k_0^2\ge2v^2$. At fixed
$\mathcal P_A,u$, the product $h_0k_0$ is maximized by $k_0=v$:
$k_0\le v$ and $k_0^2(h_0^2+k_0^2-k_0^2)$ increases with $k_0^2$
in this range. The replacement is feasible because it
decreases $h_0$ while retaining $h_0\ge0$. If $u\le\sqrt{\mathcal P_A}$,
$h_0k_0\le(h_0^2+k_0^2)/2$ gives
$y\le4(1-\mathcal P_A-uv)\le4(1-\sqrt{\mathcal P_A})$, which is attained by two
identical pure pairs. We may therefore choose $p_1=p_2$.

For $p_1=p_2$, set $w=2(p_0p_3-p_1^2)$. Direct substitution
gives the purity at prescribed $y$,
\begin{equation}
p_y(w)=1-\frac{(2+w)y}{4(1+w)}
       +\frac{y^2}{16(1+w)^2}-\frac{w^2}{2}.
\label{eq:global-four-inverse}
\end{equation}
For $-1<w<0$, the identity $(p_0-p_3)^2=1-w-4p_1^2$
gives $0\le y\le2(1-w^2)$. With $z=y/[4(1+w)]$,
$p_y(w)-p_y(0)=wz(1-(2+w)z)-w^2/2$ is convex in $z$.
Its values at $z=0$ and $(1-w)/2$ are $-w^2/2$ and
$-w^2(1+w^2)/4$, respectively, so $p_y(w)<p_y(0)$.
The case $w=-1$ has $y=0$. Hence the $w<0$ states are
dominated by the $w=0$ product value at the same purity.
For $w\ge0$, interchange $p_0,p_3$ if needed so that $p_0\ge p_3$.
Then $(p_0+p_3)^2=1+w$ and $(p_0-p_3)^2=1-w-t$ for $t=4p_1^2$.
These identities put the paired state in the feasible $(w,t)$ family
optimized in the main proof.
This proves the required bound $\mathcal U(\mathcal P_A)$ for a disjoint pair of edges.

\subsection{Spin-flip quantities for the competing edge configurations}

Let $M_I$ be the coefficient matrix for $I|I^c$ in lexicographic
order, with $I=A,A_1B_1,A_1B_2$. Use $J=\sigma_y\otimes\sigma_y$ and define
\[
Q_I=M_I^{\mathsf T}JM_I J,\quad h=\psi^{\mathsf T}\sigma_y^{\otimes4}\psi,
\quad e_I=\operatorname{Tr}(\wedge^2 Q_I).
\]
Here $\wedge^2 Q_I$ is the matrix of second-order minors.
Put $(L,L_X,L_Z)=(\det M_A,\det M_{A_1B_1},\det M_{A_1B_2})$.
With $X=\{A_1B_1,A_2B_2\}$ and $Z=\{A_1B_2,A_2B_1\}$, the two edges in a
matching share the same $e_I$, written $e_X$ and $e_Z$.
Indeed exchanging the sides exchanges the order of the two
matrix factors in $Q_I$, leaving its characteristic polynomial
unchanged. The quartic identities are
\begin{align}
&L-L_X+L_Z=0,\qquad \operatorname{Tr}Q_I=h,\nonumber\\
&e_A=h^2/4+2L-4L_X,\quad e_X=h^2/4-4L+2L_X,\nonumber\\
&e_Z=h^2/4+2L+2L_X .
\label{eq:global-four-invariants}
\end{align}
For direct verification, write $\bar i=3-i$ for the complement
of a two-bit index $i$, and $\epsilon_i=(-1)^{|i|}$. Then
$(Q_I)_{ij}=\epsilon_j\sum_{r=0}^3\epsilon_r
(M_I)_{ri}(M_I)_{\bar r,\bar j}$.
Substitution into $\sum_{i<j}(Q_{ii}Q_{jj}-Q_{ij}Q_{ji})$
and grouping the terms by the three determinants gives
Eq.~\eqref{eq:global-four-invariants}.
Also $|e_A|\le\|\wedge^2 M_A\|_F^2=\delta/2$ by
Cauchy--Schwarz and unitarity of $\wedge^2 J$.

For a cross edge $i$, write
$C_i=\mathcal C_i$, $n_i=\operatorname{Tr}(\rho_i\widetilde\rho_i)$,
and $d_i=n_i-C_i^2$, where
$\widetilde\rho_i=J\rho_i^*J$.
The four Wootters roots~\cite{Wootters1998} on that edge are the
singular values of $M_I^{\mathsf T}JM_I$, equivalently of $Q_I$
in the orientation with $i$ as the row subsystem. In particular
$n_i=\|Q_I\|_F^2$. We will use
\begin{align}
\sum_i n_i&=2\delta+|h|^2,\qquad n_i\ge |h^2-2e_I|,\label{eq:global-four-common}\\
n_i-|h|^2/4&\ge(s_1s_4-s_2s_3)^2,\label{eq:global-four-centered}\\
C_i&\le2(s_1s_2+s_3s_4),\label{eq:global-four-single}
\end{align}
where $s_1\ge\cdots\ge s_4$ are the singular values of $M_A$.
The trace estimate in Eq.~\eqref{eq:global-four-common} follows
from $|\operatorname{Tr}Q_I^2|\le\|Q_I\|_F^2$.

To see the first identity and the centered bound, project two
copies onto the antisymmetric subspaces of the two target
subsystems. The projected amplitude matrix is $\wedge^2 M_A$,
with squared norm $\delta/2$. On each side the antisymmetric
subspace splits into two three-dimensional parts, distinguished
by which physical qubit is in the singlet. The block associated
with singlets on the two sites of edge $i$ has squared norm
$n_i/4-|h|^2/16$: the two singlet contractions give the
preconcurrence matrix divided by two, and the component with
four singlets has squared norm $|h|^2/16$. The four blocks are
orthogonal, which proves the sum identity.
For the lower bound on an individual block, use the antilinear
Hodge involution on the six-dimensional exterior space. In
computational order its complementary index pairs are
$12\leftrightarrow34$, $13\leftrightarrow-24$,
$14\leftrightarrow23$. Both physical three-dimensional parts
have orthonormal real bases in the fixed space of this
involution. The exterior representation of $SU(4)$ acts there
by real orthogonal transformations because it preserves the
inner product and the volume form. The Schmidt bases may
therefore be absorbed into the real frames of the selected
block, up to an overall phase.
In the resulting Schmidt coordinates the exterior matrix
is $S_0+iT_0$. For each pair of complementary singular-value
products $p=s_is_j$, $q=s_ks_l$, the corresponding real
blocks are $(p+q)I_2/2$ in $S_0$ and $(p-q)/2$ times a
real skew-symmetric orthogonal matrix in $T_0$, up to its sign.
In particular $S_0$ and $T_0$ commute. Write the chosen block
as $F^{\mathsf T}(S_0+iT_0)E$ with real orthonormal
three-frames $E,F$. The skew-symmetric matrix
$E^{\mathsf T}S_0T_0E$ has a real unit null vector $v$.
Thus $T_0Ev$ is orthogonal to the columns of $S_0E$.
When $b_0=\min |p-q|/2>0$, the matrix $[S_0E,T_0Ev]$ has
four singular values at least $b_0$. Projection onto the
three-frame $F$ retains squared norm at least $b_0^2$,
since the discarded subspace has dimension three. This is
a lower bound on the block norm squared, and the result is
immediate when $b_0=0$. Ordering the $s_j$ gives
$2b_0=|s_1s_4-s_2s_3|$, proving Eq.~\eqref{eq:global-four-centered}.

For Eq.~\eqref{eq:global-four-single}, use the witness bases
on edge $i$ and write $M_A$ in blocks
$\left(\begin{smallmatrix}G_{00}&G_{01}\\ G_{10}&G_{11}\end{smallmatrix}\right)$,
with the selected qubits indexing the blocks. Its witness
value is at most
$2\operatorname{Re}\langle G_{00},G_{11}\rangle-2\|G_{01}\|_F\|G_{10}\|_F$.
Let $\Theta$ be entrywise conjugation in singular-vector bases
of $G_{00}$, an antilinear isometry on the blocks fixing $G_{00}$.
It has the form $\Theta(W)=U W^* V$ with symmetric unitary
$U,V$, by changing bases in a singular-value decomposition.
The real-orthogonal involution $\mathcal T$ on the full
matrix changes the ordered blocks to
$(\Theta(G_{11}),-\Theta(G_{10}),-\Theta(G_{01}),\Theta(G_{00}))$.
The witness value is bounded by
$g_0=\operatorname{Re}\langle M_A,\mathcal T(M_A)\rangle$
by Cauchy--Schwarz. The projection
$K_0=(M_A+\mathcal T(M_A))/2$ satisfies
$\|M_A-K_0\|_F^2=(1-g_0)/2$.
Writing $J_2=\left(\begin{smallmatrix}0&1\\-1&0\end{smallmatrix}\right)$
gives $\mathcal T(M)=(J_2\otimes U)M^*(J_2^{\mathsf T}\otimes V)$.
Consequently $K_0K_0^\dagger$ commutes with the antiunitary
$(J_2\otimes U)$ followed by conjugation. This antiunitary
squares to $-I$, so each eigenvector has an orthogonal partner
at the same eigenvalue. The singular values of $K_0$ thus occur
in pairs. The von Neumann trace inequality gives
$\|M_A-K_0\|_F^2\ge[(s_1-s_2)^2+(s_3-s_4)^2]/2$.
Taking the witness error to zero gives Eq.~\eqref{eq:global-four-single}.

On a positive edge, let $t$ be the sum of its three smaller
Wootters roots and $v$ their pairwise product sum. Then
$d_i=2(C_i+t)t-2v$, $v\le t^2/3$, and $E=|e_I|\le(C_i+t)t+v$
by the trace norm of $\wedge^2 Q_I$. Put $q=C_i^2$ and
$m_0=|\det M_I|$. It follows that
\begin{align}
d_i&\ge E+\phi_E(q),\nonumber\\
\phi_E(q)&=\tfrac38\bigl(\sqrt{q^2+16Eq/3}-q\bigr),\label{eq:global-four-root1}\\
d_i^2&\ge48m_0^2+36q^{2/3}m_0^{4/3},\nonumber\\
q&\le f_{m_0}(d_i-E)\quad(m_0>0),\label{eq:global-four-root2}\\
f_{m_0}(v)&=\frac{v^2(v+\sqrt{v^2+108m_0^2})}{54m_0^2}.
\nonumber
\end{align}
For the first estimate, $d_i-E\ge C_i t$ and
$E\le C_i t+4t^2/3$, whose inversion gives $\phi_E$.
For the determinant estimates use
$m_0^2\le (C_i+t)t^3/27$ by the arithmetic--geometric mean.
Then $(2C_i t+4t^2/3)^2-48(C_i+t)t^3/27
=4C_it^2(C_i+8t/9)$ and
$(C_i+8t/9)^3\ge C_i(C_i+t)^2$, proving the first inequality
in Eq.~\eqref{eq:global-four-root2}. Writing $R=d_i-E\ge C_it$
gives $27m_0^2 q^2\le R^3(q+R)$, which yields the second.
The functions $f_{m_0}$ are increasing and convex for
$v\ge0$, by the formula and the nonnegative increasing
convex factors, and satisfy $f_{m_0}(v)=m_0 f_1(v/m_0)$.

\subsection{The bounds for three and four positive edges}

Let $\ell=|L|>0$ for now and consider only $y>2\delta$.
Normalize the fourth-degree quantities by $\ell$:
\[
\begin{gathered}
g=(y-2\delta)/\ell,\quad H=|h|^2/\ell,\\
(a,b)=(|L_X|,|L_Z|)/\ell,\quad (x,u)=(|e_X|,|e_Z|)/\ell,\\
q_i=C_i^2/\ell,\quad D_i=d_i/\ell.
\end{gathered}
\]
Write $D_X=\sum_{i\in X}D_i$ and define
$k_*=4\sqrt3$ and $c_*=12-k_*$. In the three-edge case take $X$ as the matching
with both edges positive. In the four-edge case relabel so
$a\le b$. Equations~\eqref{eq:global-four-invariants} and
\eqref{eq:global-four-common} give
\[
\begin{gathered}
g=H-\sum_i D_i,\quad a+b\ge1,\quad |a-b|\le1,\\
u\le x+6,\quad H\le16+4x+8a.
\end{gathered}
\]
The root estimates retain their form in the normalized variables,
with $(E,m_0)$ replaced by $(x,a)$ or $(u,b)$, and imply
$D_i\ge k_*m_0$ in the corresponding normalized units.

Suppose all four edges are positive, and write $R_X=D_X-2x$
and $R_Z=\sum_{i\in Z}D_i-2u$. The invariant identities give
$R_X+R_Z\le4(a+b)-g$. Also
$\sum_i d_i\ge2|e_X+e_Z|\ge3|h|^2/2-\delta$.
Since $y>2\delta$, this implies $\sum_i d_i<|h|^2<2\delta<y$,
so $y/\ell>2k_*(a+b)$. If $a>0$ and $R_X\le8a$,
let $T=a+b$. Convexity and the upper bound by $f_{m_0}$
imply that $y/\ell$ is at most the maximum of
$f_a(v)+f_b(4T-v)$ at $v=0,8a$. Here we used
$f_m(v_1)+f_m(v_2)\le f_m(v_1+v_2)$ for $v_1,v_2\ge0$.
The bounds $f_1(8)<26$ and $f_1(4)<9/2$ make
both endpoint values at most $13T<2k_*T$, a contradiction.
Thus $R_X\ge8a$, which holds also for $a=0$. In particular
$R_Z\le4(b-a)-g<4$, $R_Z\le4b$, and $b>0$. The sum
$Z_q=\sum_{i\in Z}q_i$ is at most $f_b(R_Z)\le(9/8)R_Z<9/2$.

Let $q_0=\min_{i\in Z}q_i$ and $D_1$ be the loss on the
other edge of $Z$. Selecting the edge with smaller residual
loss gives $q_0\le f_b(R_Z/2)\le f_b(2b)<b$, even when
that edge has the larger concurrence. The determinant
estimate in Eq.~\eqref{eq:global-four-root2} yields
$D_1\ge k_*b+q_0$ since
$48+36z^{2/3}\ge(k_*+z)^2$ for $0\le z=q_0/b\le1$.
If $u>k_*b$, then $q_0\le3u/7$ and monotonicity of
$\phi_u$ in its argument gives $D_1\ge u+\phi_u(q_0)\ge u+q_0$.
It follows that $D_1-q_0\ge\max(k_*b,u)$.
For three positive edges this holds with $q_0=0$ directly
from the two root estimates on the positive edge of $Z$.

In either case we now use the two independent bounds on
$n_i$ for the smaller edge of $Z$ in
Eqs.~\eqref{eq:global-four-common} and \eqref{eq:global-four-centered}.
Subtracting $q_0$ to convert this edge's spin-flip trace to
its loss is offset by the preceding bound on $D_1$.
Writing $r=s_1s_4/(s_2s_3)$ and $j=r+r^{-1}-2$ gives
\begin{align}
g&\le2u-D_X-\max(k_*b,u),\qquad x\le6-g,\label{eq:global-four-trace}\\
g&\le3H/4-j-D_X-k_*b.\label{eq:global-four-det}
\end{align}
For three positive edges, retaining $\phi_u(q)$ for the
positive edge of $Z$, with $q=Z_q$, also gives
$g\le6-\phi_6(q)$. Indeed $D_X\ge2x$,
$u\le x+6$, and $E-\phi_E(q)$ is nondecreasing in $E$,
while $\phi_E(q)$ is nondecreasing in $E$. Inverting gives
$q\le4(6-g)^2/(3g)$.

\subsection{Comparison at fixed purity}

We show that
\begin{equation}
y\le 2\delta+\alpha\delta^2,\qquad
\alpha=(15-7\sqrt3)/4 ,
\label{eq:global-four-graph-gap}
\end{equation}
when three or four cross concurrences are positive.
First, $\delta^2\ge9\ell$ for $r\le\sqrt3$.
For $r\le1$, put the four squared singular values divided
by $\sqrt\ell$ in the form $(v,z,1/(rz),r/v)$, with
$v\ge z\ge1/\sqrt r\ge1$. The desired $\delta\ge3\sqrt\ell$
is equivalent to $2\sum_{i<j}\lambda_i'\lambda_j'\ge
3\sum_i\lambda_i'$ for these four entries $\lambda_i'$.
Writing $O=v+r/v$ and $I=z+1/(rz)\ge2$, the difference is
$O(2I-3)+2(r+r^{-1})-3I$. Replacing $O$ by $z+r/z$ and
then $r+r^{-1}$ by $2$ in the expanded expression
gives the lower bound $2(z+z^{-1}-1)(z+z^{-1}-2)\ge0$.
For $r\ge1$, set $v=s_2s_3$, $z=(s_2^2+s_3^2)/(2v)\ge1$.
Then $v\le1/[2(r+z)]$ and
$\delta/(4v)=z+(1+r^2-4z^2)v/2$.
This is at least $1$ if the coefficient of $v$ is
nonnegative. Otherwise it is at least
$(4rz+1+r^2)/(4(r+z))\ge(r^2+4r+1)/(4(r+1))$.
For $r\le\sqrt3$ these bounds imply $\delta^2\ge9rv^2$
using $(r^2+4r+1)^2-9r(r+1)^2=(r-1)^2(r^2+r+1)$.
For $r\ge\sqrt3$ they imply $\delta\ge4v$.
In the small-$r$ region Eq.~\eqref{eq:global-four-trace} gives
$y-2\delta\le6\ell\le(2/3)\delta^2$.

Consider $r\ge\sqrt3$ and suppose
$y-2\delta>\alpha\delta^2$. Then
$gr>16\alpha=60-28\sqrt3>J_0=23/2$ because $\ell=rv^2$.
For either $i\in X$, the other edge in $X$ is bounded by
Eq.~\eqref{eq:global-four-single}. The identity
\[
\begin{gathered}
\frac{2\delta-4(s_1s_2+s_3s_4)^2}{\ell}
=4(w_0+w_0^{-1}+r+r^{-1}-2),\\
w_0=s_1s_3/(s_2s_4)\ge r
\end{gathered}
\]
therefore gives $q_i\ge8(r+r^{-1})-8+g-Z_q$.
For three edges, substitute $Z_q\le4(6-g)^2/(3g)$
and use that $-g/3-48/g$ increases on $0<g\le6$.
This yields $q_i>A_0 r+B_0/r+8$ with
$A_0=8-48/J_0$, $B_0=8-J_0/3$. For four edges we found
$Z_q<9/2$, so $q_i>8r+8/r-25/2+g$.
Both estimates imply
\[
q_i\ge5(6-g),\qquad q_i\ge9(c_*-g).
\]
For the three-edge estimate, apply the arithmetic--geometric
mean with $4A_0(B_0+5J_0)>22^2$ and
$4A_0(B_0+9J_0)>38^2$. For the four-edge estimate use
$32(8+6J_0)>(85/2)^2$ and
$32(8+10J_0)>(25/2+9\cdot 5.1)^2$, with $c_*<5.1$.

It follows from $x\le6-g$ that $q_i\ge5x$.
For $i\in X$ we claim $D_i\ge(3x+k_*a)/2$.
If $x=0$ this follows from $D_i\ge k_*a$. Otherwise
put $z=k_*a/x$. For $z\le1/2$ use
$x+\phi_x(5x)\ge7x/4$. For $z\ge3$ use $D_i\ge k_*a$.
For $1/2\le z\le3$, Eq.~\eqref{eq:global-four-root2}
gives $D_i^3\ge216q_i a^2$. The desired estimate then
follows from $(3+z)^3/z^2\le(3+1/2)^3/(1/2)^2<180$.
Combining both edges with Eq.~\eqref{eq:global-four-trace}
gives $g\le12-x-k_*(a+b)\le c_*-x$, so now $q_i\ge9x$.

This improved estimate gives $D_i\ge 3x/2+(3+k_*/2)a$.
For $x=0$ use the determinant bound again. For $x>0$,
$\phi_x(9x)>0.88x$ proves the claim when $a/x\le7/120$.
For $z=a/x\ge7/120$, Eq.~\eqref{eq:global-four-root2} gives
$(D_i/x)^2\ge48z^2+36(81z)^{1/3}z\ge48z^2+60z>
(1.5+6.5z)^2$, and $3+k_*/2<6.5$.
Thus $D_X\ge3x+(6+k_*)a$. Substituting this and
$H\le16+4x+8a$ into Eq.~\eqref{eq:global-four-det}
gives $g\le c_*-j$, and hence
\[
gr\le(14-4\sqrt3)r-r^2-1
\le (7-2\sqrt3)^2-1=60-28\sqrt3 .
\]
This contradicts the strict initial bound. Continuity
extends Eq.~\eqref{eq:global-four-graph-gap} to $\ell=0$:
approximate $M_A$ by normalized invertible coefficient
matrices. The original three positive edges remain positive
for sufficiently close approximants.

Finally, $\mathcal U(\mathcal P_A)>2\delta+(731/1000)\delta^2$ for $\mathcal P_A<1$.
For $\mathcal P_A\le1/3$, the trial $w=0$ gives
$(\mathcal U(\mathcal P_A)-2\delta)/\delta^2\ge 2/(1+\sqrt{\mathcal P_A})^2\ge25/32$.
For $1/3\le \mathcal P_A<1$, take
$w=4\delta/11$ and $y_0=2\delta+(731/1000)\delta^2$.
This is a feasible value of $y$ at that $w$ because
$y_0+2w^2<2$. Equation~\eqref{eq:global-four-inverse} gives
\[
\begin{aligned}
\frac{16(1+w)^2}{\delta^2}\,[p_{y_0}(w)-\mathcal P_A]
&=\frac{49}{15125}+\frac{7549}{332750}\delta\\
&\quad{}+\frac{114715401}{14641000000}\delta^2>0.
\end{aligned}
\]
The purity at fixed $w$ decreases with $y$, and at
$y=2(1-w^2)$ it is $(1+w^2)/4<1/3$. A feasible $y>y_0$
therefore attains the desired $\mathcal P_A$. Since $\alpha<731/1000$,
all states with three or four positive edges are strictly
below $\mathcal U(\mathcal P_A)$. The single-star bound is also strict relative
to $\mathcal U(\mathcal P_A)$ for $\mathcal P_A<1$. For $\mathcal P_A=1$ the state is a product across
$A|B$ and every cross concurrence vanishes. Together with
the disjoint-edge reduction and the attaining states of
Eq.~\eqref{eq:param_state}, this completes the proof.
\par\endgroup

\section{\texorpdfstring{\revisedtext{Proof of Theorem~\ref{thm:six-family-optimum}}}{Proof of Theorem 4}}
\label{app:sixproof}
{
We first reduce the maximization in Theorem~\ref{thm:six-family-optimum}
to nonnegative amplitudes. Replacing each $a_k$ by $|a_k|$ preserves
$\rho_A$ and hence $\mathcal P_A$. For $i\ne j$, the reduction
$\rho_{A_iB_j}$ is diagonal and thus has zero concurrence.
The matched reduction $\rho_{A_iB_i}$ is supported on
$|00\rangle$ and $|11\rangle$, so
\[
\begin{aligned}
\mathcal C_{A_iB_i}
&=2\big|a_0a_1^*+2a_1a_2^*+a_2a_3^*\big|\\
&\leq 2\big(|a_0a_1|+2|a_1a_2|+|a_2a_3|\big).
\end{aligned}
\]
Equality holds exactly when the nonzero products $a_ka_{k+1}^*$
($k=0,1,2$) share a common phase.
The tuple $(|a_0|,|a_1|,|a_2|,|a_3|)$ attains the right-hand side
for each matched pair. Thus taking moduli cannot decrease $y$,
and every maximizing complex tuple gives a maximizing nonnegative
tuple in the family}
\begin{equation}
|\Psi\rangle=\sum_{z\in\{0,1\}^3}a_{|z|}|z\rangle_A|z\rangle_B,
\qquad a_i\geq0.
\label{eq:six-proof-state}
\end{equation}
The argument combines analytical exclusions with exact polynomial elimination,
Sturm root counts, and rational interval sign tests. Thus it is a
computer-assisted proof for this restricted family. It does not establish
optimality over arbitrary six-qubit states; the latter remains the conjecture
supported by the numerical searches described in the main text.

\subsection{Constrained problem and boundary points}
For the nonnegative four-amplitude family considered here, define
\begin{equation}
f=a_0a_1+2a_1a_2+a_2a_3,
\qquad
y=12f^2,
\label{eq:C_f_y}
\end{equation}
together with the normalization and fixed-purity constraints
\begin{align}
\langle\Psi|\Psi\rangle&=a_0^2+3a_1^2+3a_2^2+a_3^2 =1,
\label{eq:C_norm}\\
{\mathcal P_A}&=a_0^4+3a_1^4+3a_2^4+a_3^4 ={\mathcal{P}_0}.
\label{eq:C_purity}
\end{align}
Since $f\geq0$, maximizing $y$ is equivalent to maximizing $f$.
The feasible set is compact and nonempty for $1/8\leq\mathcal P_0\leq1$,
so a maximum exists. Nonemptiness also follows from the identical paired
product states, which attain
\begin{equation}
y_{\mathrm{prod}}(\mathcal P_0)=6(1-\mathcal P_0^{1/3}).
\label{eq:six-proof-product}
\end{equation}
At $\mathcal P_0=1/8$ all eight computational-basis probabilities are equal,
giving $a_i=1/\sqrt8$ and $y=3$. At $\mathcal P_0=1$, only $a_0=1$ or
$a_3=1$ is possible, and $y=0$. Below we assume $1/8<\mathcal P_0<1$.

We first show that no maximum can have a zero amplitude.
Consider first the case in which the positive amplitudes are not
all equal. Suppose, for contradiction, that a local maximum $a^*$
has at least one zero amplitude and two unequal positive amplitudes
$a_i^*,a_j^*$.
The derivatives of $f$ are
\begin{equation}
\left(\frac{\partial f}{\partial a_0},\ldots,
\frac{\partial f}{\partial a_3}\right)
=(a_1,a_0+2a_2,2a_1+a_3,a_2).
\end{equation}
In the sequence $a_0^*,a_1^*,a_2^*,a_3^*$, some zero entry must be
adjacent to a positive entry, since both types occur. Thus there is an
index $p$ with $a_p^*=0$ and
\begin{equation}
\left.\frac{\partial f}{\partial a_p}\right|_{a^*}>0.
\label{eq:six-proof-positive-direction}
\end{equation}

Set $a_p=\varepsilon$, $a_i=a_i^*+t_i$, and $a_j=a_j^*+t_j$, keeping
all other amplitudes fixed. Let $G(\varepsilon,t_i,t_j)$ be the vector
of constraint residuals $(\langle\Psi|\Psi\rangle-1,
{\mathcal P_A}-\mathcal P_0)^{\mathsf T}$ for the perturbed state.
With $(w_0,w_1,w_2,w_3)=(1,3,3,1)$, its correction Jacobian at the origin is
\begin{align}
J&=\begin{pmatrix}
2w_i a_i^*&2w_j a_j^*\\
4w_i(a_i^*)^3&4w_j(a_j^*)^3
\end{pmatrix},\nonumber\\
\det J&=8w_iw_j a_i^*a_j^*
\bigl[(a_j^*)^2-(a_i^*)^2\bigr]\ne0.
\label{eq:six-proof-correction-jacobian}
\end{align}
The implicit function theorem~\cite{KrantzParks2013} therefore gives smooth
corrections $t_i(\varepsilon),t_j(\varepsilon)$, vanishing at zero, such that
\begin{equation}
G\bigl(\varepsilon,t_i(\varepsilon),t_j(\varepsilon)\bigr)=0.
\label{eq:six-proof-feasible-correction}
\end{equation}
Since the explicit changes in the constraints are $w_p\varepsilon^2$
and $w_p\varepsilon^4$, we have $\partial_\varepsilon G(0,0,0)=0$.
Differentiating the last identity at zero yields
$J(t_i'(0),t_j'(0))^{\mathsf T}=0$. Invertibility of $J$ and Taylor's
theorem then give $t_i(\varepsilon),t_j(\varepsilon)=O(\varepsilon^2)$.
Consequently, along the corrected feasible curve,
\begin{equation}
f(a(\varepsilon))-f(a^*)=
\left.\frac{\partial f}{\partial a_p}\right|_{a^*}
\varepsilon+O(\varepsilon^2)>0
\end{equation}
for sufficiently small $\varepsilon>0$. The corrected positive amplitudes
remain positive by continuity, so nonnegativity is also preserved.
This contradicts local maximality and excludes this case.

The remaining boundary case has all positive amplitudes equal. Let
$\eta_i\in\{0,1\}$ indicate their support, and put
\begin{equation}
d=\eta_0+3\eta_1+3\eta_2+\eta_3,\qquad
\ell=\eta_0\eta_1+2\eta_1\eta_2+\eta_2\eta_3.
\end{equation}
Then $a_i=\eta_i/\sqrt d$, $\mathcal P_0=1/d$, and $y=12\ell^2/d^2$.
The distinct possibilities for proper nonempty supports, excluding the
$d=1$ endpoint, are
\begin{equation}
(d,\ell)\in\{(2,0),(3,0),(4,0),(4,1),(5,1),(6,2),(7,3)\}.
\end{equation}
For each pair, exact rational comparison gives
$(1-2\ell^2/d^2)^3>1/d$. This is precisely
$12\ell^2/d^2<6(1-d^{-1/3})$, so these points are strictly dominated by
Eq.~\eqref{eq:six-proof-product}. All interior-purity maxima consequently
have $a_i>0$.

\subsection{Stationarity and ordering}
At a positive point the gradients of the constraints are dependent only
when all $a_i^2$ are equal, which is the already treated $\mathcal P_0=1/8$
endpoint. Thus every remaining maximum satisfies the Lagrange equations for
\begin{equation}
\mathcal L=f-\lambda(\langle\Psi|\Psi\rangle-1)
-\mu({\mathcal P_A}-\mathcal P_0):
\end{equation}
\begin{align}
a_1&=2\lambda a_0+4\mu a_0^3,\nonumber\\
a_0+2a_2&=6\lambda a_1+12\mu a_1^3,\nonumber\\
2a_1+a_3&=6\lambda a_2+12\mu a_2^3,\nonumber\\
a_2&=2\lambda a_3+4\mu a_3^3.
\label{eq:six-proof-stationary}
\end{align}
Multiplication by the corresponding amplitudes and summation also gives
$f=\lambda+2\mu\mathcal P_0$, an independent consistency check.

Amplitude reversal $(a_0,a_1,a_2,a_3)\mapsto(a_3,a_2,a_1,a_0)$ preserves both
constraints and $f$, so we may choose $a_0\geq a_3$. Moreover,
\begin{equation}
f(a_0,a_1,a_2,a_3)-f(a_0,a_2,a_1,a_3)
=(a_0-a_3)(a_1-a_2).
\label{eq:six-proof-order}
\end{equation}
Any oppositely ordered point has a strictly better feasible partner and
cannot be a maximum.

\subsection{Exclusion of reflection-symmetric stationary points}
If $a_0=a_3$, the first and last equations of
Eq.~\eqref{eq:six-proof-stationary} imply $a_1=a_2$.
Write these amplitudes as $a_0=a_3=\alpha$ and $a_1=a_2=\beta$.
Solving the two constraints, with $q=\sqrt{24\mathcal P_0-3}$, gives
\begin{align}
\alpha_\pm^2&=(1\pm q)/8,&\beta_\pm^2&=(3\mp q)/24,\\
y_\pm&=\frac{9-q^2}{6}
+\frac{\sqrt{(1\pm q)(3\mp q)^3}}{2\sqrt3}.
\end{align}
The plus branch exists for $1/8\leq\mathcal P_0\leq1/2$, and the minus
branch for $1/8\leq\mathcal P_0\leq1/6$. On their common interior,
\begin{equation}
(1+q)(3-q)^3-(1-q)(3+q)^3=16q^3>0,
\end{equation}
so $y_+>y_-$. To exclude the plus branch itself, set
$t=\beta/\alpha\in(0,1)$. The stationary equations yield
\begin{equation}
4\mu\alpha^2=-\frac{3t+1}{3t(t+1)},\qquad
2\lambda=t-4\mu\alpha^2.
\end{equation}
The direction $(1,0,0,-1)$ is tangent to both constraints. Along this direction
the constrained second variation is
\begin{equation}
(1,0,0,-1)\nabla^2\mathcal L(1,0,0,-1)^{\mathsf T}
=-2t+\frac{4(3t+1)}{3t(t+1)}>0.
\end{equation}
Indeed, after multiplication by $3t(t+1)$, the numerator exceeds
$12t+4-12t^2>0$. Constraint regularity supplies a feasible curve with this
tangent, so the plus branch is not a local maximum. Its zero-amplitude
endpoints have already been excluded. Neither symmetric branch can therefore
maximize the interior-purity problem.

\subsection{Reduction of the asymmetric stationary equations}
For the remaining points introduce four real auxiliary quantities
\begin{equation}
a_0=\alpha+\delta,\quad a_3=\alpha-\delta,\quad
a_1=\beta+\epsilon,\quad a_2=\beta-\epsilon,
\end{equation}
with $\alpha>0$, $\delta>0$, and define
\begin{equation}
u=\frac{\beta}{\alpha},\qquad v=\frac{\epsilon}{\delta},\qquad
s=\frac{\delta^2}{\alpha^2}.
\label{eq:six-proof-change}
\end{equation}
Strict positivity is equivalent to
\begin{equation}
u>0,\qquad 0<s<1,\qquad v^2s<u^2.
\label{eq:six-proof-physical}
\end{equation}
In particular, $u=(a_1+a_2)/(a_0+a_3)$.
Normalization yields
\begin{equation}
\alpha=\frac{1}{\sqrt{2R}},
\qquad
R=1+3u^2+s(1+3v^2),
\end{equation}
and therefore
\begin{equation}
\begin{aligned}
(a_0,a_1,a_2,a_3)=\frac{1}{\sqrt{2R}}
\bigl(&1+\sqrt{s},\,u+v\sqrt{s},\\
      &u-v\sqrt{s},\,1-\sqrt{s}\bigr).
\end{aligned}
\label{eq:C_amplitudes}
\end{equation}

Set $L=2\lambda$ and $M=4\mu\alpha^2$. Adding and subtracting the outer
equations in Eq.~\eqref{eq:six-proof-stationary}, and then the inner equations,
gives, respectively,
\begin{align}
u&=L+M(1+3s),&v&=L+M(3+s),\nonumber\\
1+2u&=3Lu+3M(u^3+3uv^2s),\nonumber\\
1-2v&=3Lv+3M(3u^2v+v^3s).
\label{eq:six-proof-reduced}
\end{align}
Since $s<1$, the first line implies
\begin{equation}
M=\frac{v-u}{2(1-s)},\qquad L=u-M(1+3s).
\end{equation}
Substituting into the last two equations and multiplying by $2(1-s)$ gives
two equations linear in $s$:
\begin{equation}
c+bs=0,\qquad \widetilde c+\widetilde b s=0,
\label{eq:six-proof-linear}
\end{equation}
where
\begin{align}
c&=4u+3vu-3vu^3-9u^2+3u^4+2,\nonumber\\
b&=-9v^3u+9v^2u^2+9vu-3u^2-4u-2,\nonumber\\
\widetilde c&=-9v^2u^2+3v^2+9vu^3-9vu-4v+2,\nonumber\\
\widetilde b&=4v-3vu+3v^3u+9v^2-3v^4-2.
\label{eq:six-proof-coefficients}
\end{align}
Eliminating $s$ factors the resultant into a nonzero constant,
$v-u$, and the quartic polynomial $Q_u(v)$, where
\begin{align}
Q_u(v)
={}&(12u^3-3u)v^4
+\left(-12u^4+9u^2+8u+1\right)v^3
\nonumber\\
&-\left(9u^3+3u\right)v^2\\
&+\left(3u^4+8u^3+3u^2-16u-4\right)v
-u^3+4u.
\label{eq:C_Qu}
\end{align}
 The factor $v=u$ forces $M=0$ and
$L=u$, while the last two equations in Eq.~\eqref{eq:six-proof-reduced}
would require $1+2u=3u^2$ and $1-2u=3u^2$ simultaneously. This is impossible
for $u>0$. 
Thus $Q_u(v)=0$ is necessary, and, whenever $b\neq0$,
\begin{equation}
s=-\frac{c}{b}
=
\frac{
4u+3vu-3vu^3-9u^2+3u^4+2
}{
9v^3u-9v^2u^2-9vu+3u^2+4u+2
}.
\label{eq:C_s_uv}
\end{equation}
If $b=0$, the two original linear equations must be used
directly instead of dividing by $b$.

At $u=1$, the quartic factors as
\begin{equation}
Q_1(v)=3(3v-1)(v-1)(v+1)^2.
\end{equation}
The root $v=1/3$ gives $s=0$, and $v=1$ gives $s=1$; neither is an asymmetric
positive interior point. At $v=-1$, both linear equations vanish identically,
giving the alternating family $a_0=a_2$, $a_1=a_3$ with
$y=6-24\mathcal P_0$. Its ordering product in
Eq.~\eqref{eq:six-proof-order} is $-(a_0-a_1)^2$, so it is excluded except
at the uniform endpoint.

At $u=1/2$, the coefficient of $v^4$ vanishes, and direct substitution gives
\begin{equation}
16Q_{1/2}(v)=104v^3-42v^2-161v+30.
\end{equation}
This cubic changes sign across each of the disjoint rational intervals
\begin{equation}
\begin{aligned}
v_-&\in(-1.155,-1.154),\\
v_0&\in(0.181,0.182),\quad v_+\in(1.376,1.377).
\end{aligned}
\end{equation}
It therefore has exactly one root in each interval and no other roots.
At $u=1/2$, the coefficients in Eq.~\eqref{eq:six-proof-coefficients} reduce to
\begin{equation}
c=\frac{31+18v}{16},\qquad
b=\frac{-19+18v+9v^2-18v^3}{4}.
\end{equation}
Rational interval evaluation gives $c>0$ and $b<0$ on all three intervals.
In the order $(v_-,v_0,v_+)$, the signs of $b+c$ are $(+,-,-)$, and those
of $b/4+v^2c$ are $(+,-,+)$. Since $s=-c/b$, the negative root has $s>1$,
whereas the larger positive root has $v^2s>1/4$; both violate the strict
physical inequalities. Only $v_0$ satisfies $0<s<1$ and $v^2s<1/4$.
Thus the degree drop leaves exactly one admissible root at $u=1/2$.
At $u=2$, the root $v=0$ gives $c=22$ and $b=-22$, hence $s=1$,
and is likewise excluded from the positive asymmetric interior.

\subsection{Exact root classification}
To classify all remaining roots, form the resultants~\cite{CoxLittleOShea2015} with respect to $v$
of $Q_u(v)$ and each of
\begin{equation}
\partial_v Q_u(v),\quad c,\quad b+c,\quad u^2b+v^2c,\quad b,\quad v,
\label{eq:six-proof-projections}
\end{equation}
and include the zeros of the leading coefficient of $Q_u$.
These detect repeated roots, $s=0$, $s=1$, $v^2s=u^2$, a vanishing denominator,
and a change in the sign of $v$. Away from their zeros the real-root count
and the strict physical inequalities cannot change.

The positive projection values consist of the already treated exceptional
values $1/2$, $1$, and $2$, together with the two positive roots of
\begin{equation}
g_6(u)=3u^6+6u^5-9u^4-18u^3+3u^2+6u+1,
\end{equation}
and the one positive root of
\begin{equation}
j_6(u)=27u^6-54u^5-45u^4-98u^3-21u^2-24u-1.
\end{equation}
Their approximate values are $0.683014866344$, $1.609995126152$, and
$2.999185989559$, respectively. 
All other nonconstant factors have no positive roots, as verified by
Sturm counts with exact rational arithmetic.
The factor $g_6$ occurs in the projection resultants associated with
the physical boundaries
\[
s=0,\qquad s=1,\qquad v^2s=u^2,
\]
as well as with the division exception $b=0$, whereas $j_6$ arises
from the projection resultant associated with $b=0$. At each positive
root of $g_6$ or $j_6$, the exceptional value of $u$ and all four
roots of $Q_u(v)$ are enclosed in certified rational intervals.
The two linear equations in Eq.~\eqref{eq:six-proof-linear} are then
checked directly, and physical admissibility is certified by exact
rational interval arithmetic. Thus possible division exceptions are
handled without dividing by $b$, and no isolated physical solutions
are lost.

In each intervening open interval, every real root is isolated at a
rational sample value of $u$. For $b\neq0$, physical admissibility is
equivalent to
\begin{equation}
cb<0,\qquad
(c+b)b>0,\qquad
(u^2b+v^2c)b>0.
\label{eq:six-proof-signs}
\end{equation}
Rational interval evaluation determines all three signs without
floating-point root classification.
The resulting counts, after merging adjacent cells with identical
physical counts, are
\begin{equation}
\begin{array}{c|cc}
u\text{ interval}&v>0\text{ physical roots}&v<0\text{ physical roots}\\\hline
(0,1/2)&1&0\\
(1/2,1)&1&1\\
(1,2)&1&1\\
(2,\infty)&1&0
\end{array}
\label{eq:six-proof-counts}
\end{equation}
Together with the exceptional cases above and the two symmetric families,
this exhausts the positive stationary points. All $v<0$ solutions are
excluded by Eq.~\eqref{eq:six-proof-order}. There remain a principal positive
branch with $0<u<1$ and a secondary positive branch with $u>1$.

\subsection{Exclusion of the secondary positive branch}
The comparison with this branch can be made uniformly, without matching
individual purity values. To specify the exact sign certificates, define
\begin{align}
R_b&=(1+3u^2)b-(1+3v^2)c,\nonumber\\
T_b&=(u+u^2)b-(v-v^2)c,\nonumber\\
W_b&=(1+3u^4)b^2-6cb(1+3u^2v^2)+c^2(1+3v^4).
\end{align}
For $b\neq0$, substitution of $s=-c/b$ gives
\begin{equation}
{\mathcal P_A}=\frac{W_b}{2R_b^2},\qquad y=\frac{12T_b^2}{R_b^2}.
\end{equation}
The possible crossings of ${\mathcal P_A}=1/3$ and $y=7/4$ are therefore
detected by
\begin{align}
\operatorname{Res}_v(Q_u,3W_b-2R_b^2)&=0,\nonumber\\
\operatorname{Res}_v(Q_u,48T_b^2-7R_b^2)&=0.
\label{eq:six-proof-bound-resultants}
\end{align}
After the already listed projection factors are removed, the first resultant
has a degree-28 factor with no roots on $u>1$. The second has a degree-30
factor with exactly three roots there, approximately
$1.966522324411$, $2.840389581875$, and $3.825086269378$.
At each of their rational isolating intervals, the unique physical positive
root satisfies $48T_b^2-7R_b^2<0$ by interval arithmetic. These projected
crossings therefore belong to other roots. The denominator exceptions are
checked in the same way using Eq.~\eqref{eq:six-proof-linear}.
A sign test at $u=2$, followed by continuity and the absence of a physical
crossing, establishes on the entire secondary branch
\begin{equation}
{\mathcal P_A}<\frac13,\qquad y<\frac74.
\end{equation}
On the other hand, a feasible paired product state at the same purity has
\begin{equation}
y_{\mathrm{prod}}\geq6(1-3^{-1/3})>\frac74.
\end{equation}
The final strict inequality is equivalent to $4913>4608$ after cubing
$17/24>3^{-1/3}$. Thus the entire secondary branch is strictly dominated.

\subsection{Uniqueness and coverage of the principal branch}
The exact classification selects a unique physical root with $0<v<u$ for
each $0<u<1$. On this branch, the coefficient $b$ in
Eq.~\eqref{eq:six-proof-coefficients} satisfies
\[
-b=2(1-u)(3u+1)+9u(u-v)(1-v^2)>0,
\]
so the expression for $s$ in Eq.~\eqref{eq:C_s_uv} is well defined.
The root location is consistent with
$Q_u(0)=u(4-u^2)>0$ and $Q_u(u)=16u^2(u^2-1)<0$.
Its purity and objective are
\begin{align}
{\mathcal P_A}(u)&=\frac{1+3u^4+6s(1+3u^2v^2)+s^2(1+3v^4)}{2R^2},\nonumber\\
y(u)&=\frac{12[u+u^2+s(v-v^2)]^2}{R^2}.
\label{eq:six-proof-curve}
\end{align}
To verify strict monotonicity without relying on a plot, differentiate
$Q_u(v(u))=0$. Wherever $b\neq0$, let
\begin{equation}
\begin{aligned}
\mathcal D
={}&\big[(\partial_u W_b)R_b-2W_b\partial_u R_b\big]\partial_v Q_u\\
&-\big[(\partial_v W_b)R_b-2W_b\partial_v R_b\big]\partial_u Q_u.
\end{aligned}
\end{equation}
Then
\begin{equation}
\frac{d{\mathcal P_A}}{du}=\frac{\mathcal D}{2R_b^3\partial_v Q_u}.
\end{equation}
After known projection factors are removed,
$\operatorname{Res}_v(Q_u,\mathcal D)$ has a degree-44 factor with exactly one
root in $(0,1)$, approximately $0.480160623449$. At that root the physical
solution has $v\simeq0.177772226713$, and rational interval evaluation gives
$d{\mathcal P_A}/du<0$; thus the resultant zero comes from another branch.
The degree-drop point $u=1/2$ and the root of $g_6$ in $(0,1)$ are checked
separately, again with a strictly negative derivative on the physical root.
There is no remaining zero or singularity on that root, and consequently
${\mathcal P_A}(u)$ is strictly decreasing throughout $(0,1)$.

Finally, compactness guarantees a maximum at every interior purity, and the
preceding exclusions leave only the principal branch. It must therefore
cover the entire interval $(1/8,1)$. Strict monotonicity makes this coverage
one-to-one and gives the endpoint limits
${\mathcal P_A}(u)\to1$ as $u\to0^+$ and ${\mathcal P_A}(u)\to1/8$ as $u\to1^-$.
Consequently, the parameterization
\eqref{eq:C_amplitudes}, together with the quartic condition
\eqref{eq:C_Qu} and
\eqref{eq:C_s_uv}, specifies the unique maximizing
nonnegative amplitude tuple with $a_0>a_3$ at each
interior purity. Amplitude reversal supplies the
equivalent second tuple.
This completes the maximization within Eq.~\eqref{eq:six-proof-state}.

\begin{samepage}
All computer-assisted algebraic steps used above, including Sturm
root counts, root isolations, and interval sign tests, are carried
out with exact rational arithmetic. Decimal values quoted in this
appendix serve only to indicate the locations of certified rational
isolating intervals and play no role in the rigorous sign
certifications.
The code and verification reports supporting the computer-assisted
steps in this appendix are provided in Ref.~\cite{Dong2026ConcurrenceCertificates}.\par
\end{samepage}

\begin{fixedmatchingrevision}
\section{\texorpdfstring{Proof of Theorem~\ref{thm:fixed-matching}}{Proof of Theorem 5}}
\label{app:fixed-matching}

\subsection{Reduction to paired amplitudes}
\label{app:matching-reduction}

Consider first a pure state. Choose local bases making each positive
matched concurrence arbitrarily close to its canonical witness
value in Eq.~(66) of Ref.~\cite{Eisert2007Witnesses}. The changes of
basis can be made simultaneously because the matched pairs are
disjoint. In the chosen axes the witness expectation has the form
$2\operatorname{Re}\rho_{00,11}-r\rho_{01,01}-r^{-1}\rho_{10,10}$
with $r>0$. Zero-concurrence pairs require no witness.

To compress one matched pair, write the coefficient matrix as
$2\times2$ blocks $M_{uv}$, with $u,v$ indexing all other bits on
the respective sides. Replace each block by the diagonal matrix
of its decreasing singular values. The pair marginal was a sum
of unnormalized pure-state projectors from these blocks. Its
original concurrence is at most $2\sum_{uv}|\det M_{uv}|$ by
convexity, and this value is attained by the compressed pair
whose unequal-bit populations vanish. In each retained witness
on another pair the diagonal populations are unchanged. Each
coherence contribution is an inner product of two blocks, whose
real part cannot decrease by von Neumann's trace inequality.
Any equal-bit support established by a previous compression is
preserved because its unequal-bit blocks are zero.

The purity is a sum of traces of products
$M_{uv}M_{u'v}^{\dagger}M_{u'v'}M_{uv'}^{\dagger}$.
For any four $2\times2$ factors let $R,r$ be the products of their
larger and smaller singular values, respectively. The larger singular
value $z$ of their product satisfies $z\le R$, and the product
of its singular values is $Rr$. Thus the absolute trace is at
most $z+Rr/z\le R+r$ for $z\ge\sqrt{Rr}$, with singular
cases following by continuity. The compressed term equals $R+r$,
so the purity cannot decrease.

After every matched pair is compressed, the state is supported
on equal bit strings $z$ on $A,B'$. For each $z$, replace the
remaining-output amplitude vector by its Euclidean norm $f(z)$,
and place the remaining qubits in a fixed pure state. The marginal
on $A$ keeps the same diagonal probabilities $f(z)^2$. Each
matched coherence is a sum of inner products between amplitude
vectors and can only increase under this replacement by
Cauchy--Schwarz. Interpolating the probabilities $f(z)^2$ toward
uniform then restores the original purity. Each matched
concurrence is a sum of geometric means in these probabilities.
Its concavity and its uniform value $1$ guarantee that this
interpolation cannot lower it. Finally let the witness errors
tend to zero, using compactness at fixed purity.

It suffices to show that among such paired states an optimizer
can be chosen invariant under permutations of the $m$ coordinates.
Write $X_i$ for the bit flip on coordinate $i$. With
$\sum_z f(z)^2=1$, the purity and objective are
\[
 \begin{aligned}
 P(f)&=\sum_z f(z)^4,\qquad C_i(f)=\langle f,X_i f\rangle,\\
 Y(f)&=\sum_{i=1}^m C_i(f)^2 .
 \end{aligned}
\]
Here $P(f)$ is the subsystem purity and $Y(f)$ is the matched sum.
Complex phases cannot improve the objective, since taking moduli
can only increase each absolute paired coherence. At the endpoint
purities, the uniform vector and a vector supported on the origin
give the respective optima. We treat interior purities below.

\subsection{Rearrangements of paired amplitudes}
\label{app:matching-rearrangements}

Sort every coordinate fiber so that its
larger entry is at bit zero. This preserves the two constraints, preserves
the corresponding $C_i$, and does not decrease any other $C_j$ by
two-term rearrangement. Sorting preserves the orderings along all previously sorted
coordinates and produces a coordinatewise decreasing maximizer.

When $C_i=0$, sortedness implies the entire bit-one slice vanishes.
When $C_i=1$, equality in Cauchy-Schwarz implies $X_i f=f$.
Removing such coordinates factors out fixed pure or uniform
vectors. The remaining vector maximizes its own objective at its
own purity, since a better vector there could be extended by the
same factors. For a nonempty set of remaining coordinates, keep
the notation $f$ for the resulting vector and $m$ for the number of
remaining coordinates. Call these coordinates active.

If the support has size $k<2^m$, a missing entry adjacent to a positive
entry gives a strictly positive first variation of $Y$ upon adding a
small positive amplitude there. If two positive entries are distinct,
their two gradients for norm and purity are independent, so corrections
of second order in those entries restore both constraints. For equal
positive entries, $Y\le\sum_i C_i=2|E|/k\le\log_2 k$, where $E$
are the internal cube edges on the support. The last bound follows by
induction splitting the support into two slices of sizes $k_0\ge k_1$,
using at most $k_1$ crossing edges and
$h_2(k_1/k)\ge 2k_1/k$ by concavity of binary entropy.
For $1<k<2^m$, the equally entangled product of $m$ pairs at
purity $1/k$ attains $2m(1-2^{-u/m})>u=\log_2 k$, by strict concavity
in $u$ and the values at zero and $m$. The case $k=1$ has no active
axes. Consequently the active maximizer has full support. It is not
constant and the multipliers obey
\begin{equation}
\label{eq:matching-stationarity}
 \sum_i C_i X_i f=\lambda f-\mu f^3 .
\end{equation}
Subtract the two equations along an $i$ fiber. If the difference of
the two amplitudes vanishes, the weighted sum of all its neighboring
fiber differences is zero. As these are nonnegative and all weights
are positive, connectedness forces $C_i=1$. Thus every fiber
decreases strictly. Dividing \eqref{eq:matching-stationarity} by $f$ at the largest and smallest
vertices gives $\mu>0$.

Suppose a real unit
vector $g$ has $P(g)>P$ and $C_i(g)\ge C_i(f)$ for every $i$. First replace it by $|g|$. Next interpolate its probabilities
toward the uniform vector to return to $P$. Concavity of the geometric
mean gives each new concurrence at least the chord between its initial
value and one. This strictly beats $Y(f)$.

\subsubsection{Walsh coefficients on a face}
For any nonempty set $S$ of coordinates, define the alternating face
difference at fixed spectator bits $z$ by
\[
 D_S f(z)=\sum_{u\in\{0,1\}^S}(-1)^{|u|}f(u,z).
\]
Proceed by induction on $|S|$. For a single coordinate this is strict decrease along each fiber.
Apply the orthonormal Walsh transform on $S$ to $f(u,z)$, calling
its coefficients $q_T(z)$, $T\subseteq S$. For every proper
$T\subsetneq S$, these coefficients are strictly positive by summing
the lower-order differences (and by positivity for $T=\varnothing$).
Replacing $q_S(z)$ by its modulus for all $z$ leaves all $C_i$
on $S$ unchanged since $X_i$ is diagonal there. It cannot reduce
any other $C_i$ because those terms are inner products between real
Walsh vectors. Purity is the sum over $z$ of
\[
 2^{-|S|}\sum_{T_1\triangle T_2\triangle T_3\triangle T_4=\varnothing}
          q_{T_1}(z)q_{T_2}(z)q_{T_3}(z)q_{T_4}(z).
\]
If the top coefficient is negative at some $z$, the term indexed by
$\varnothing,\{i\},S\setminus\{i\},S$ there increases strictly and no
term decreases. This contradicts optimality by the purity interpolation above. If the top coefficient vanishes,
take the $S$-coefficient of \eqref{eq:matching-stationarity} at this $z$. Its left side is
nonnegative, while the right side is strictly negative because the
Walsh transform of $f^3$ contains the strictly positive product indexed
by $\varnothing,\{i\},S\setminus\{i\}$ and no negative terms.
Thus every coefficient is strictly positive on every face. In particular
the Walsh coefficients of $f^2$ on each face are strictly positive by
the Walsh product rule.

\subsubsection{The two-copy transform}
Regard $F(x,y)=f(x)f(y)$ as a real unit vector on two copies. At each
coordinate pair use the orthonormal basis
\[
 |00\rangle,\quad |11\rangle,\quad
 (|01\rangle+|10\rangle)/\sqrt2,\quad
 (|01\rangle-|10\rangle)/\sqrt2.
\]
This keeps the disagreement set $D=\{i:x_i\ne y_i\}$ and the common
bits $z$ outside $D$ fixed. It acts exactly as the Walsh transform
on the orientation $u=x_D$, with $y_D=\bar u$. Replace every
transformed coefficient by its modulus and invert the basis change,
obtaining a real matrix $G$ with Frobenius norm one. Odd Walsh degrees
on any disagreement set initially vanish by symmetry under exchange of
copies, and still vanish. Thus $G=G^T$. On a disagreement block with
fixed spectator bits $z$, the function being transformed is
$H(u)=f(u,z)f(\bar u,z)$, where $\bar u$ is the bitwise complement.

\begin{itemize}
\item $X_i^{(1)}+X_i^{(2)}$ is entrywise nonnegative. Its only nonzero
  one-site couplings connect each of $|00\rangle,|11\rangle$ to the
  symmetric disagreement vector with coefficient $\sqrt2$.
\item Multiplication by $f(x)^2$ on the first copy acts separately for
  each $D,z$. Its matrix elements there are
  $2^{-|D|/2}\widehat{f(\cdot,z)^2}(S\triangle T)$, with the
  orthonormal Walsh convention. All are strictly positive by the preceding Walsh-coefficient argument.
\end{itemize}

Let $g(x)=(\sum_y G(x,y)^2)^{1/2}$. By Cauchy-Schwarz on the rows,
symmetry of $G$, and the first operator sign,
\[
 C_i(g)\ge\langle G,X_i^{(1)}G\rangle
 =\tfrac12\langle G,(X_i^{(1)}+X_i^{(2)})G\rangle\ge C_i(f).
\]
By the second sign,
\[
 \begin{aligned}
 \sqrt{P(f)P(g)}&\ge\sum_x f(x)^2g(x)^2
 =\sum_{x,y} f(x)^2G(x,y)^2\\
 &\ge\sum_{x,y} f(x)^2F(x,y)^2=P(f).
 \end{aligned}
\]
If any coefficient of $H$ is negative, the last inequality is strict
because its common block has a strictly positive constant coefficient.
The resulting $P(g)>P(f)$ contradicts optimality by purity interpolation. This proves the claim about $H$,
including nonnegativity of the two-bit alternating coefficient
$f_{00}f_{11}-f_{01}f_{10}$.

\subsubsection{Strict inequalities at a maximizer}

In the same basis the tensor product of \eqref{eq:matching-stationarity} with $f$, added in the
two possible orders, gives
\[
 2\lambda F=\left[\sum_i C_i(X_i^{(1)}+X_i^{(2)})
              +\mu(f(x)^2+f(y)^2)\right]F .
\]
On each disagreement block multiplication by $f(y)^2$ contributes
the same Walsh element as $f(x)^2$ times
$(-1)^{|S\triangle T|}$. Their sum therefore has strictly positive
entries between any two even indices and zero entries of opposite
parity. The entire right side in the transformed basis is nonnegative.
In every even component it is strictly positive by the contribution
from the constant coefficient alone. Hence all even orientation
coefficients are strictly positive on the active cube.

The same argument gives a stronger statement. For any set $J$ of coordinates
and any $D\subseteq J$, fix the outside bits $z$. Then every Walsh
coefficient of the function
\[
 x\longmapsto f(x,z)f(x\oplus 1_D,z),\qquad x\in\{0,1\}^J
\]
is nonnegative, and the coefficients indexed by $S\subseteq J$
with $|S\cap D|$ even are strictly positive on the active cube.

Indeed, on $J$ take as the two-copy basis all four normalized vectors
$(|00\rangle\pm|11\rangle)/\sqrt2,\ (|01\rangle\pm|10\rangle)/\sqrt2$.
Outside $J$ use the disagreement basis above: keep $00,11$
separate but transform $01,10$ to their normalized sum and difference.
For any total disagreement set $D'$, this takes a Walsh transform
on $J\cup D'$ with identical spectator bits fixed on its complement.
Every basis vector is now a swap eigenvector, so antisymmetric
coefficients vanish before and after taking moduli. The matrix of
$X_i^{(1)}+X_i^{(2)}$ is entrywise nonnegative in each of the two
local bases. Multiplication by $f(x)^2$ is strictly positive within
each transform block on the active cube. The absolute-value argument and the two-copy
stationary equation give the same sign conditions: the two-copy potential has coefficients
proportional to
\[
  \big(1+(-1)^{|T\cap D'|}\big)\widehat{f(\cdot,z)^2}(T)
\]
for Walsh-index difference $T$ in that block. Taking $D'=D\subseteq J$
gives exactly the claimed coefficients.

For any two coordinates, denote the $00,10,01,11$ amplitude
slices by $a,b,c,d$. Then $2(ad-bc)$ decreases
along every spectator coordinate: take $D=\{i,j\}$ and
$S=J=\{i,j,k\}$ with any spectator $k$. The corresponding
coefficient has the sign of the difference between its two values.

\subsection{No inactive coordinates at an interior optimum}
\label{app:matching-active}

Taking moduli and sorting do not decrease any concurrence, and hence preserve each concurrence at a maximum.
Factor off all zero and unit axes.
If no active axes remain, $P=2^{-k}$, $Y=k$, $0<k<m$, beaten
by $2m(1-2^{-k/m})>k$ by strict concavity. Hence at least one active
axis remains. Use $f$ for the normalized active vector. It maximizes at
its own purity, and restoring any one removed axis also gives a maximizer
in the resulting dimension. By Appendix~\ref{app:matching-rearrangements}, $f$ is
positive, strictly decreasing and log-supermodular on each face.
Put $A=\sum_i C_i X_i$. The multiplier equation on the active cube is
\[
                       \lambda f=Af+\mu f^3,\qquad \mu>0 .
\]

A positive weight is log-supermodular if its two-by-two face
determinants are nonnegative. Under such a weight, increasing
functions have nonnegative covariance. This follows by induction. Conditioning a bit to be zero
or one preserves log-supermodularity. The likelihood ratio of the
one-slice to the zero-slice is increasing in the other bits. By
inductive association in the zero-slice, tilting by this ratio
raises the expectation of an increasing function. Thus conditional
expectations of increasing functions increase with the conditioned
bit. The covariance decomposition and the elementary one-bit
inequality finish induction. The same association holds for two
decreasing functions. Also the sum of the two slices is log-supermodular.
Indeed on any remaining face the two coordinate indicators have
nonnegative covariance by the just-proved association on the associated
three-cube, which is precisely the determinant inequality for the sum.

\subsubsection{Zero matched concurrence}
Pick an active axis and write $f=(a,b)$ with $a>b>0$ entrywise.
Using $C_i=2\sum ab$, take the inner product of the first slice
equation with $b$ and the second with $a$, then subtract:
\[
      \mu\sum ab(a^2-b^2)=2\sum ab\ \sum (a^2-b^2).
\]
Put $B=\sum b^2$, $q=b^2/B$, $r=a/b>1$. The ratio $r$
is decreasing by log-supermodularity. With expectations normalized
using the indicated weights, the identity gives
\[
 \frac{\mu\sum b^4}{2 B^2}
 =\frac{\mathbb E_q r\,\mathbb E_q(r^2-1)}
        {\mathbb E_{q^2}[r(r^2-1)]}\le1 .
\]
Indeed $q$ is log-supermodular, and tilting it by the decreasing
function $q$ increases the expectation of the decreasing product
$r(r^2-1)$. The latter's $q$-expectation dominates the product
of expectations by association.

If an empty coordinate is restored, use the variation
$(f,0)\mapsto(f,\varepsilon g)$ and adjust two distinct positive
entries of the old slice at second order to restore both constraints.
The coefficient of $\varepsilon^2$ in
$Y-2\lambda\|f\|^2+\mu P(f)$ is
$2\langle g,(A-\lambda I+2ff^T)g\rangle$.
It must be nonpositive because taking moduli can only improve
the objective of a signed variation. Thus
$\lambda I-A-2ff^T\succeq0$.
Its restriction to the test vectors $(b,0),(0,b)$ is
\[
 \begin{pmatrix}H&-4LB\\-4LB&2L^2+H-2B^2\end{pmatrix},
\]
where $L=\sum ab>B$ and $H=\mu\sum b^4\le2B^2$.
Its determinant is at most $4L^2B^2-16L^2B^2<0$.

\subsubsection{Unit matched concurrence}
Restore one uniform axis if present. At
$\tilde f=(f,f)/\sqrt2$ the corresponding multipliers are
$\tilde\lambda=\lambda+1,\ \tilde\mu=2\mu$ by direct substitution.
The odd variation $(g,-g)/\sqrt2$ is tangent to both constraints.
All first variations of the concurrences vanish in this direction.
The second variation of
$Y-2\tilde\lambda\|\tilde f\|^2+\tilde\mu P(\tilde f)$
therefore requires
\begin{equation}
\label{eq:matching-uniform-hessian}
                 K=(\lambda+2)I-A-3\mu\operatorname{diag}(f^2)
                      \succeq0.
\end{equation}
Both norm and purity gradients are independent on the restored cube,
since $f$ is positive and nonconstant.

Use an old active axis and the orthonormal sum and difference coordinates
$u=(a+b)/\sqrt2$, $v=(a-b)/\sqrt2$. Write
\[
 \begin{aligned}
 A_0&=\sum u^2,\qquad B_0=\sum v^2,\\
 C&=A_0-B_0=C_i,\qquad L=\sum uv,\qquad h=v/u,\\
 N_j&=\sum u^2h^j,\qquad M_j=\sum u^4h^j .
 \end{aligned}
\]
Thus $A_0+B_0=1,\ A_0>1/2,\ L=N_1,\ B_0=N_2$.
The function $h$ is decreasing, lies in $(0,1)$, and $u$
is decreasing and log-supermodular by the marginal property above.
With $A_{-i}=\sum_{k\ne i}C_k X_k$, the slice equations read
\[
 \begin{split}
  (\lambda-C-A_{-i})u&=\tfrac\mu2(u^3+3uv^2),\\
  (\lambda+C-A_{-i})v&=\tfrac\mu2(v^3+3u^2v).
 \end{split}
\]
Taking cross inner products yields
$\mu(M_1-M_3)=2CL$. In these same coordinates, the matrix of
the quadratic form \eqref{eq:matching-uniform-hessian} on $(v,0),(0,v)$ is
\begin{equation}
\label{eq:matching-uniform-form}
 \begin{pmatrix}
 4B_0^2-\mu M_4&-3\mu M_3\\
 -3\mu M_3&2B_0-\mu M_4
 \end{pmatrix}.
\end{equation}
Indeed the off-diagonal block is $-3\mu uv$ and the diagonal
blocks on $v$ follow from the second slice equation.

Set $x=B_0/A_0$ and $\eta=L/\sqrt{A_0 B_0}\in(0,1]$.
For $j=3,4$, tilting the weights $u^2$ by $u^2$ and using
association gives $M_j/M_0\ge N_j/A_0$. Log-convexity of the
moments gives $N_3\ge B_0^2/L$ and $N_4\ge B_0^3/L^2$.
By the power mean inequality,
\[
 \begin{aligned}
 R=\frac{M_3}{M_1}&\ge\left(\frac{M_3}{M_0}\right)^{2/3}
       \ge x\eta^{-2/3}\ge x,\\
 \frac{M_4}{M_1}&\ge\left(\frac{M_4}{M_0}\right)^{3/4}
       \ge x^{3/2}\eta^{-3/2}.
 \end{aligned}
\]
Since $C/(1-R)\ge A_0$, the cross identity implies
\[
 \mu M_3\ge2 B_0\sqrt{A_0 B_0}\,\eta^{1/3},\qquad
 \mu M_4\ge 2 B_0^2/\sqrt\eta .
\]
If $\eta\le1/4$, the first diagonal entry in \eqref{eq:matching-uniform-form} is nonpositive
and its off-diagonal entry nonzero. Otherwise the diagonal product,
if both diagonals are nonnegative, is at most $4B_0^3$, whereas
the squared off-diagonal is at least
$36 A_0 B_0^3\eta^{2/3}>18\cdot4^{-2/3}B_0^3>4B_0^3$.
In either case \eqref{eq:matching-uniform-hessian} is impossible. This excludes uniform coordinates.

\subsection{Permutation symmetry at the optimum}

Suppose two axes are not exchangeable. Denote the vectors of amplitudes
at $00,10,01,11$ on them by $a,b,c,d$, indexed by all remaining
bits. Sorting $b,c$ pointwise preserves $C_i+C_j$, increases
$|C_i-C_j|$ strictly if $b-c$ has both signs, and cannot lower
any other concurrence by two-term rearrangement on each spectator edge. After relabeling, $b\ge c$
with some strict inequality. Put
\[
 \begin{aligned}
 u&=(a+d)/\sqrt2,\qquad v=(a-d)/\sqrt2,\\
 s&=(b+c)/\sqrt2,\qquad t=(b-c)/\sqrt2,\\
 \alpha&=4\langle u,s\rangle,\qquad \beta=4\langle v,t\rangle.
 \end{aligned}
\]
Here $\alpha=C_i+C_j>\beta=C_i-C_j>0$.
Write $A=\sum_{\ell\ne i,j}C_\ell X_\ell$. In the multiplier equation
$\lambda f=\sum C_\ell X_\ell f+\mu f^3$ we have $\mu>0$.
With $K=\lambda I-A$ it becomes
\begin{equation}
\label{eq:matching-block-stationarity}
 \begin{aligned}
 Ku&=\alpha s+\mu(a^2-ad+d^2)u,\\
 Ks&=\alpha u+\mu(b^2-bc+c^2)s,\\
 Kv&=\beta t+\mu(a^2+ad+d^2)v,\\
 Kt&=\beta v+\mu(b^2+bc+c^2)t.
 \end{aligned}
\end{equation}
The last equation forces $t>0$ everywhere since $v>0$.
In particular $a>b>c>d>0$ pointwise.

To apply positive association below, define $D=v^2-t^2$ and
$E=2(ad-bc)$ for the next two paragraphs. The inequalities $a-b>0$, $c-d>0$, $a-c>0$, and $b-d>0$
give $D>0$. The strict face determinant gives $E>0$. The last two
equations in \eqref{eq:matching-block-stationarity} express
$(v,t)$ as a positive eigenvector of a matrix with bit flips along
the spectator coordinates and a further bit flip between the two slices.
The potential on the spectator bits and the extra bit (zero for $v$)
is additively supermodular. Indeed the individual potentials have
nonnegative mixed differences by the positive alternating differences of $a,b,c,d$
and the product rule for differences. Their contrast is $2D+3E/2$,
and the individual potentials decrease in the spectator bits.
The contrast decreases because the two-copy transform
shows that $E$ decreases, and the identity
\[
 2D=[(a-b)+(c-d)][(a-c)+(b-d)]
\]
shows that $D$ decreases by positivity of the mixed Walsh differences.

A matrix consisting of positive bit flips and such a
diagonal potential has a log-supermodular positive top eigenvector.
Apply its exponential to the constant vector for a large positive time.
The product formula realizes the exponential as a limit of alternations
of the diagonal exponential and independent one-bit heat operators.
The diagonal exponential is a log-supermodular weight, and the one-bit
kernel with entries $\cosh(\delta C),\sinh(\delta C)$ on and off
the diagonal has determinant one. Thus multiplication by the former
and convolution with the latter preserve log-supermodularity, using
closure under products and marginalization as in
Appendix~\ref{app:matching-active}. They also preserve decreasingness
in each spectator bit because the diagonal is decreasing there and
the heat kernel has larger diagonal than off-diagonal entries.
Taking the normalized large-time limit gives the assertion by
Perron-Frobenius, since positive bit flips connect the cube. In
particular $v,t$ are decreasing and log-supermodular on the spectator
cube, and $h=t/v$ is increasing.

The equations for $u,s$ have the same form with $\alpha$ replacing
$\beta$ and potentials $a^2-ad+d^2=2v^2+ad$ and
$b^2-bc+c^2=2t^2+bc$. Both are decreasing and additively
supermodular, since a positive decreasing log-supermodular function
has nonnegative mixed differences, and the same holds for its square.
Their contrast is $2D+E/2$. Thus $u,s$ are decreasing and log-supermodular, and $z=s/u$ is
increasing. Also $r=v/u$ decreases since
$d/a$ increases by log-supermodularity of the original amplitudes.

\subsubsection{Moment inequalities}

Use the ratios $r=v/u,\ z=s/u,\ w=t/u,\ h=t/v=w/r$.
They satisfy
\begin{equation}
\label{eq:matching-ratio-bounds}
 0<r<1,\qquad 0<h<z<1,\qquad z^2-w^2<1-r^2.
\end{equation}
These follow from the strict mixed difference $a+d>b+c$,
the inequality $ac>bd$, and $ad>bc$, respectively.
In addition,
$(z\pm w)/(1+r)$ increase while $(z\pm w)/(1-r)$ decrease.
The last four ratios are $b/a,c/a$
and $b/d,c/d$, so use the original face determinants.

Let $E$ denote expectation with weights $u^2/\sum u^2$ and define
the scalar moments
\[
 \begin{aligned}
 p&=Er,\qquad q=Er^2/p,\qquad D=Ez,\\
 k&=Ew/D,\qquad B=Erz/D,\qquad C=Erw/(kD).
 \end{aligned}
\]
The letter $C$ here is a scalar ratio, distinct from $C_i$.
Then
\begin{equation}
\label{eq:matching-moment-bounds}
 \begin{gathered}
 0<p\le q<1,\qquad 0<k<B\le p,\qquad 0<C\le q,\\
 B-kC\le (1-k)\frac{p(1+q)}{1+p}.
 \end{gathered}
\end{equation}
Indeed $k<B$ uses $h<z$, and $B\le p$ uses opposite monotonicity
of $r,z$. The bound on $C$ uses opposite monotonicity of $r,h$
with weights $uv$. The last bound uses opposite monotonicity of
$r,(z-w)/(1+r)$ with weights $u(u+v)=\sqrt2 ua$, a product
of log-supermodular functions.

Take cross inner products of the $u,v$ equations and of the
$s,t$ equations in \eqref{eq:matching-block-stationarity}. Symmetry of $K$ gives
\[
 \begin{split}
 2\mu E[r\,ad]&=\alpha E[rz]-\beta E[w],\\
 2\mu E[wz\,bc]&=\alpha E[w]-\beta E[rz].
 \end{split}
\]
Since $\beta/\alpha=kC$, the quotient is
\[
 \frac{E[wz\,bc]}{E[r\,ad]}
      =k\,\frac{1-BC}{B-k^2 C}.
\]
Under the weight $uv$, the product $hz$ increases and $bc$
decreases, while $bc<ad$ pointwise. Hence
\begin{equation}
\label{eq:matching-tilt-lower}
             kp\,\frac{1-BC}{B-k^2 C}< E[wz].
\end{equation}

\subsubsection{Upper bounds for the auxiliary moments}

Under the weight $u^2 r(1-r)=\sqrt2 vd$, apply negative covariance
to $h$ and $(z+w)/(1-r)$. This gives
\begin{equation}
\label{eq:matching-moment-upper}
 \begin{aligned}
 E[w(z+w)]&\le \frac{E[w(1-r)]\,E[r(z+w)]}{E[r(1-r)]}\\
 &= \frac{k(1-C)(B+kC)D^2}{p(1-q)}.
 \end{aligned}
\end{equation}
The remaining scale $D$ can be bounded without a third moment.
Use the weight $u^2 r(1+r)=\sqrt2 va$, which is log-supermodular.
The two functions $(z+w)/(1+r)$ and $(z-w)/(1+r)$ increase
together. Positive covariance and \eqref{eq:matching-ratio-bounds} imply
\begin{equation}
\label{eq:matching-moment-scale}
 \begin{aligned}
 \frac{D^2(B^2-k^2 C^2)}{p(1+q)}
 &\le E\left[\frac{r(z^2-w^2)}{1+r}\right]\\
 &< E[r(1-r)]=p(1-q).
 \end{aligned}
\end{equation}
To combine \eqref{eq:matching-moment-upper}--\eqref{eq:matching-moment-scale} with $E[z^2-w^2]<1-pq$, we need one more
bound on $E[z^2]$. Put
\[
 J_*=\frac{p(1-BC)}{B-k^2C}.
\]
We claim $J_*<E[z^2]$. The function
$F=(w/z)bc=(t/s)bc$ is decreasing. Along an edge on which $t/s$
decreases this is clear. If the ratio increases, use instead
$F=ts[1-(t/s)^2]/2$, with $t,s$ decreasing. Under the
log-supermodular weight $us$, negative covariance of $F,z$
gives $E[wz\,bc]\le E[z^2]E[w\,bc]/D$.
Also $E[w\,bc]< (kD/p)E[r\,ad]$ by negative covariance of $h,bc$
under $uv$ and $bc<ad$. Substituting into the exact quotient
proves the claim.

Add $J_*<E[z^2]$ to $kJ_*<E[wz]$ from \eqref{eq:matching-tilt-lower}.
Using \eqref{eq:matching-ratio-bounds}, \eqref{eq:matching-moment-upper} and \eqref{eq:matching-moment-scale} yields
\begin{equation}
\label{eq:matching-moment-conflict}
 (1+k)J_*<1-pq+\frac{kp(1+q)(1-C)}{B-kC}.
\end{equation}

\subsubsection{Exclusion of unequal coordinates}

All denominators below are positive by \eqref{eq:matching-moment-bounds}. Subtract the right side
of \eqref{eq:matching-moment-conflict} from its left side and divide by $p$. Direct factorization gives
\begin{equation}
\label{eq:matching-factorization}
 \begin{aligned}
 &\frac{(1+k)(1-BC)}{B-k^2 C}-\frac1p+q
                 -\frac{k(1+q)(1-C)}{B-kC}\\
 &=\frac1B-\frac1p+
   \frac{B-k}{B-kC}
      \left[q-C+\frac{k C(B+k)(C-B)}{B(B-k^2 C)}\right].
 \end{aligned}
\end{equation}
If $C\ge B$, the right side is nonnegative by \eqref{eq:matching-moment-bounds}.
For $C<B$, set $W=p(1+q)/(1+p)$. Then
\[
 \begin{gathered}
 k(B-C)\le(1-k)(W-B),\\
 \frac{C(B+k)(1-k)}{B(B-k^2 C)}
 \le\frac{B+k}{B(1+k)}\le2 .
 \end{gathered}
\]
Moreover $2(W-B)=2(p-B)+2p(q-p)/(1+p)\le2(p-B)+(q-p)$.
The bracket in \eqref{eq:matching-factorization} is therefore at least
$q-B-2(W-B)\ge-(p-B)$. Its prefactor lies in $[0,1]$,
whereas $1/B-1/p=(p-B)/(pB)\ge p-B$. The right side is again
nonnegative, contradicting \eqref{eq:matching-moment-conflict}.

Thus no unequal pair of axes exists. The sorted optimum is invariant
under each coordinate transposition, so its amplitudes depend only
on Hamming weight. This proves the upper bound and attainment for pure states.

\subsection{Mixed states}

Write $Y_{\rm M}(\rho)=\sum_i\mathcal C_{A_i B_i}^2$ for the
matched sum and $P=\operatorname{Tr}\rho_A^2$. Apply the affine-slice
argument following Conjecture~\ref{conj:paired-boundary} with
$Y_{\rm M}$ as the convex objective. It gives a pure state $\sigma$
with $Y_{\rm M}(\sigma)\ge Y_{\rm M}(\rho)$ and
$\operatorname{Tr}\sigma_A^2\ge P$.
Interpolating the probabilities of symmetric paired states toward
uniform shows that $\mathcal U_m$ is nonincreasing. Therefore
\[
 Y_{\rm M}(\rho)\le Y_{\rm M}(\sigma)
 \le\mathcal U_m(\operatorname{Tr}\sigma_A^2)\le\mathcal U_m(P).
\]
The pure optimizers still attain this upper bound over mixed states.

\end{fixedmatchingrevision}

\end{document}